\documentclass[11pt,a4paper]{article}
\usepackage{amsmath,amssymb,amsthm,mathtools}
\usepackage[margin=27mm]{geometry}
\usepackage[T1]{fontenc}
\usepackage[utf8]{inputenc}
\usepackage{lmodern}
\usepackage{hyperref}
\hypersetup{hidelinks,unicode=true,pdfauthor={Tomohiro Kanda},pdftitle={Measure-Averaged Extensions of the Resolvent CCR Algebra and Their Dynamics}}
\numberwithin{equation}{section}
\theoremstyle{definition}
\newtheorem{mainthm}{Main Theorem}

\newtheorem{theorem}{Theorem}[section]
\newtheorem{lemma}[theorem]{Lemma}
\newtheorem{proposition}[theorem]{Proposition}
\newtheorem{corollary}[theorem]{Corollary}
\newtheorem{definition}[theorem]{Definition}

\theoremstyle{definition}
\newtheorem*{remark}{Remark}
\newtheorem*{notice}{Note}
\allowdisplaybreaks[2]
\title{Measure-Averaged Extensions of the Resolvent CCR Algebra and Their Dynamics}

\author{Tomohiro Kanda\\{\small\texttt{math.kanda.1103@gmail.com}}}
\date{}
\begin{document}
\maketitle

\begin{abstract}
We construct a measure-averaged resolvent algebra for infinite anharmonic crystals. This extended algebra is independent of the choice of Weyl representation that is strongly continuous with respect to the Hilbert space norm topology. It admits a split surjection onto the original algebra, with the diffuse ideal as its kernel. A characterization in terms of total variation norm continuity under radial dilations yields closure under time averaging and invariance under bounded self-adjoint perturbations belonging to the algebra. We construct infinite-volume dynamics for massive harmonically coupled lattices with bounded multi-site interactions satisfying appropriate moment conditions. When the free generator is bounded and every nonzero direction has an infinite-dimensional cyclic space, the quotient dynamics coincides with the free dynamics, including in the thermodynamic limit. Furthermore, for periodic lattices with harmonic coupling, we show that the smallest extension closed under time averaging lies strictly between the original resolvent algebra and the measure-averaged extension.
\end{abstract}

\section{Introduction and Main Results}\label{sec:1}

A longstanding problem in the study of CCR algebras is that physically relevant time evolutions do not necessarily preserve the Weyl CCR algebra \cite{ref:17}. The resolvent CCR algebra introduced by Buchholz and Grundling \cite{ref:12} made it possible to treat a broader class of dynamical systems. Nevertheless, as discussed by Buchholz \cite{ref:8} and in our previous paper \cite{ref:23}, there are dynamics that fail to preserve even the resolvent CCR algebra.

To address the problem of dynamical invariance for infinite anharmonic crystals raised in our previous paper, we construct the measure-averaged extension of the CCR algebra and show that the dynamics considered there preserves this algebra.

We treat the case in which the interaction perturbations are bounded. It remains open whether the algebra is invariant under dynamics beyond the assumptions of this paper; in particular, dynamical invariance under unbounded perturbations is left for future investigation.

\subsection{Relation to previous work}\label{sec:1.1}

\par\medskip\noindent\textbf{Local oscillator systems.}\par\smallskip

Kanda--Matsui \cite{ref:24} and Buchholz \cite[Proposition 3.4]{ref:8} constructed oscillator dynamics with bounded interactions on quasi-local resolvent algebras generated by fields of finite support. Our algebra $\mathcal{R}_1$ includes $\ell^1$ directions of infinite support, and the unbounded harmonic coupling between lattice sites is incorporated into the free dynamics. Thus, the invariance of the existing local algebras is consistent with the need for the extension considered here. For the statistical mechanics of anharmonic crystals with harmonic couplings and unbounded confining on-site potentials, see \cite[Introduction, Eqs. (2)–(3)]{ref:1}. We restrict the anharmonic perturbations to bounded ones.

\par\medskip\noindent\textbf{Dynamical extensions.}\par\smallskip

Buchholz's extension for Bose fields \cite{ref:9} uses a bounded inverse limit of particle-number sectors. Deuchert--Lampart--Lemm \cite[Propositions 2.4 and 3.1]{ref:16} applied this construction to infinite lattice Bose systems and established invariance under Bose--Hubbard-type dynamics. Their propagation estimates and equilibrium-state results use moment conditions on local particle numbers. In addition, \cite[Section 1]{ref:11} studies algebras generated by dynamical orbits and point-norm continuous subdynamics obtained through time integration. For extensions to particle-number-changing field algebras and their dynamical stability, see \cite{ref:10}. We do not claim novelty for time averaging or dynamical extensions themselves. Our measure-averaged algebra does not use particle-number decompositions or the orbits of any particular interacting dynamics; it is closed under time averaging for linear symplectic dynamics and admits arbitrary bounded self-adjoint perturbations within the algebra. For covariant representations and crossed product hosts for actions not assumed to be point-norm continuous, see \cite{ref:2,ref:20,ref:21}. The stability of the cross property under bounded perturbations established in \cite[Proposition 3.27]{ref:21} is distinct from our assertion of invariance of the observable algebra itself.

\par\medskip\noindent\textbf{Measure algebras and restriction maps.}\par\smallskip

Honegger--Rieckers--Schlafer \cite[Sections 3 and 5]{ref:22} studied twisted convolution and integrated Weyl representations. Their basic measure algebra is the total variation norm closure of measures on finite-dimensional subspaces, and the representation independence in Lemma 6(b) concerns that algebra. Here we use the subalgebra of all finite Borel measures for the Hilbert topology that are continuous under radial dilations, allowing measures that assign zero mass to every finite-dimensional subspace. Although Section 5 of their paper also discusses integrated representations of general Borel measures, the norm independence in Lemma 6(b) is stated for the aforementioned measure algebra. Georgescu--Iftimovici \cite{ref:19} established restriction homomorphisms and localization by translations to infinity for the ordinary field $C^*$-algebra. We extend these constructions to the measure-averaged extension and construct a split surjection onto its finite-dimensional component. Buchholz--van Nuland \cite{ref:13} use smooth finite-dimensional parameter integrals to prove norm density of the linear span of basic resolvents. Our finite-dimensional membership lemma allows general finite Borel measures and is used to identify the image of the splitting map. We make no claim of novelty for integrated resolvents themselves. The relation between finite-dimensional Weyl quantization and the resolvent algebra is also studied in \cite{ref:30} (see the corrigendum \cite{ref:31}).

\par\medskip\noindent\textbf{Thermodynamic limits.}\par\smallskip

We use the propagation estimates and the construction of limits in the works of Nachtergaele et al. \cite[Theorems 2.1, 4.3, 5.1]{ref:27} and \cite{ref:26}. For general quasi-locality estimates, see \cite{ref:28}. The construction of infinite-particle dynamics on the classical resolvent algebra \cite[Theorem 14]{ref:32} is an invariance result in a setting distinct from the quantum measure-averaged extension. We do not claim new Lieb--Robinson (LR) estimates; our objective is to realize the limit as a group of automorphisms of an explicit extended observable algebra. Results overlapping with \cite{ref:23}, concerning membership of finite-dimensional averages, distance estimates for non-membership, and cyclicity, are treated as preliminary lemmas.

\subsection{Main results}\label{sec:1.2}

Let $(X,\sigma)$ be a separable strongly symplectic real Hilbert space, and use a faithful Fock representation with strongly continuous Weyl operators $W(f)=e^{i\phi(f)}$. For a finite complex Borel measure $\mu$ and $V\in C_0(\mathbb R)$, define, using strong operator integration,
\[
C_\mu(V)=\int_X V(\phi(f))\,d\mu(f),\qquad \mathcal{M}=C^*(\mathcal{R},\{C_\mu(V)\})
\]
where $\mathcal{R}$ denotes the resolvent CCR algebra.

\begin{mainthm}[Split extension]
\label{main:A}

For every closed linear subspace $N$, there exists a restriction homomorphism $P_N:\mathcal M\to\mathcal M_N$. The point-norm limit of the restrictions to finite-dimensional subspaces gives a split surjection $P_{\mathrm{fin}}$, and
\[
0\longrightarrow\mathcal{J}_d\longrightarrow\mathcal{M}\xrightarrow{P_{\mathrm{fin}}}\mathcal{R}\longrightarrow0
\]
is a split exact sequence. Its kernel $\mathcal{J}_d$ is the closed two-sided ideal generated by averages with respect to measures whose total variation vanishes on every finite-dimensional subspace.

See Theorems 2.7 and 2.8 and Corollary 2.9.

\end{mainthm}

\begin{mainthm}[Representation independence and radial characterization]
\label{main:B}

Let $B_\mu=\int_X W(f)d\mu(f)$ and $d_r(f)=rf$. In the presence of a compatible complex structure, the norm of $B_\mu$ is independent of the choice of unital Weyl representation on a nonzero Hilbert space that is strongly continuous in the Hilbert topology. Furthermore,
\[
\mathcal{M}=\overline{\{B_\mu:\mu\in\mathfrak S(X)\}}^{\|\cdot\|},
\]
where $\mathfrak S(X)$ is the set of finite complex Borel measures satisfying $\|(d_r)_*\mu-\mu\|_{\mathrm{TV}}\to0$ as $r\to1$ ($r>0$).

See Proposition 2.10 and Theorem 3.1.

\end{mainthm}

\begin{mainthm}[Dynamical invariance]
\label{main:C}

Suppose that a strongly continuous linear symplectic group $T_t$ is implemented by $e^{itH_0}$. Denoting the free dynamics by $\alpha_t^0$, we have, for every $h\in L^1(\mathbb R)$ and $A\in\mathcal{M}$,
\[
S_h(A)=\int h(t)\alpha_t^0(A)dt\in\mathcal{M}.
\]

For every bounded self-adjoint $V_{\mathrm{int}}\in\mathcal{M}$ and $t\in\mathbb R$,
\[
\operatorname{Ad}e^{it(H_0+V_{\mathrm{int}})}(\mathcal{M})=\mathcal{M}.
\]

See Theorems 3.2 and 3.4.

\end{mainthm}

\begin{mainthm}[Thermodynamic limit]
\label{main:D}

On a countable lattice, let $X=\ell^2(\Gamma;\mathbb R^2)$ and $X_1=\ell^1(\Gamma;\mathbb R^2)$, equipped with the standard symplectic form. Put $\mathcal{R}_1=\mathcal{R}_{X_1}$ and let $\mathcal{M}_1$ be the algebra generated by $\mathcal{R}_1$ and averages with respect to measures concentrated on $X_1$. Under the implementation assumption of Main Theorem C, assume $T_tX_1=X_1$. If the dynamics induced by bounded self-adjoint finite-volume perturbations $V_\Lambda\in\mathcal{M}_1$ converges in norm for every $A\in\mathcal{R}_1$ and every time in $B(\mathcal H)$, then
\[
\alpha_t(A)=\lim_\Lambda\operatorname{Ad}e^{it(H_0+V_\Lambda)}(A),\qquad A\in\mathcal{M}_1,
\]
exists in norm and defines a group of automorphisms of $\mathcal{M}_1$. Uniform convergence on compact time intervals is inherited from the assumed convergence, and the limiting orbits are strong* continuous when the convergence is uniform.

See Theorems 4.1 and 4.2 and Corollary 4.3. The application to multi-site interactions uses the LR estimates and Fourier-measure moment conditions in that section.

\end{mainthm}

\begin{mainthm}[Free quotient dynamics]
\label{main:E}

Under the assumptions of Main Theorem C, let $T_t=e^{tB}$ with $B$ bounded, and suppose that the cyclic space $\operatorname{span}\{T_tf:t\in\mathbb R\}$ of every nonzero direction $f$ is infinite-dimensional. For every bounded self-adjoint $V_{\mathrm{int}}\in\mathcal{M}$,
\[
P_{\mathrm{fin}}\circ\alpha_t^{H_0+V_{\mathrm{int}}}=\alpha_t^0\circ P_{\mathrm{fin}},\qquad \alpha_t^{H_0+V_{\mathrm{int}}}(A)-\alpha_t^0(A)\in\mathcal{J}_d\quad(A\in\mathcal{M}).
\]

The identity for the quotient dynamics also passes to the norm thermodynamic limits of Main Theorem D.

See Theorem 5.1 and Corollary 5.2.

\end{mainthm}

\begin{mainthm}[Minimal extension closed under time averaging]
\label{main:F}

For the coupled massive nearest-neighbor periodic lattice in Section 6, the smallest unital $C^*$-subalgebra of $\mathcal{M}_1$ that contains $\mathcal{R}_1$ and is closed under all $S_h$ satisfies
\[
\mathcal{R}_1\subsetneq\mathcal A_\infty\subsetneq\mathcal{M}_1.
\]

This algebra is invariant under the free dynamics and under bounded self-adjoint perturbations belonging to it.

See Propositions 6.1 and 6.2 and the subsequent remark. Neither extension is asserted to be the smallest invariant algebra for a single interacting dynamics, nor do we assert point-norm continuity of the action on the whole algebra.

\end{mainthm}

\section{Construction and structure of the extended resolvent algebra}\label{sec:2}

\subsection{Construction of the extended CCR algebra}\label{sec:2.1}

Let $(X,\sigma)$ be a real symplectic space. When using a real Hilbert space $\mathcal{H}_{\mathbb R}$, we put
\[
X=\mathcal{H}_{\mathbb R}\oplus \mathcal{H}_{\mathbb R}
\]
and define the symplectic form by
\[
\sigma(f_1\oplus f_2,g_1\oplus g_2)
=\langle f_1,g_2\rangle-\langle g_1,f_2\rangle.
\]

Unless otherwise stated, we assume throughout that $X$ is a separable real Hilbert space and is strongly symplectic. Strong symplecticity means that the map
\[
X\ni g\longmapsto \sigma(g,\cdot)\in X^*
\]
is an isomorphism of Banach spaces, where $X^*$ denotes the continuous dual space of $X$.

For a linear subspace $E\subseteq X$, define its symplectic orthogonal complement by
\[
E^\sigma:=\{f\in X\mid \sigma(g,f)=0,\ \forall g\in E\}.
\]

In a regular representation, writing $\phi(f)$ for the field operator corresponding to $f\in X$, the Weyl operator is defined by
\[
W(f)=\exp(i\phi(f)).
\]

The Weyl relations are given by
\[
W(f)W(g)=e^{-\frac{i}{2}\sigma(f,g)}W(f+g).
\]

The $C^*$-algebra generated by Weyl operators satisfying these relations is called the Weyl CCR algebra and is denoted by $\mathcal W(X,\sigma)$. For the precise definition, see Bratteli--Robinson II \cite{ref:6}.

In particular, for a subspace $E$ of $X$, take a continuous linear functional $h\in X^*$ vanishing on $E$. By strong symplecticity,
\[
h(f)=-\sigma(z,f),\qquad f\in X
\]
holds for some vector $z\in X$. The Weyl relations then imply, for every $r\in\mathbb R$,
\[
W(rz)\phi(f)W(rz)^*=\phi(f)+rh(f)I.
\]

\begin{definition}[Resolvent CCR algebra]
\label{res:2.1}
Consider the resolvents of the field operators,
\[
R(\lambda,f)=(i\lambda I-\phi(f))^{-1},
\qquad \lambda\in\mathbb R\setminus\{0\}.
\]

The unital $C^*$-algebra generated by them is called the resolvent CCR algebra and is denoted by $\mathcal R(X,\sigma)$. For the precise definition, see Buchholz--Grundling \cite{ref:12}.

For an arbitrary real linear subspace $N\subseteq X$, let $\mathcal R_N$ be the unital $C^*$-subalgebra generated by the resolvents in directions belonging to $N$, i.e.,
\[
\mathcal R_N=C^*(I,\{R(\lambda,f)\mid f\in N,\ \lambda\in\mathbb R\setminus\{0\}\}).
\]

In particular, write $\mathcal R=\mathcal R_X=\mathcal R(X,\sigma)$. This definition of a concrete subalgebra does not require nondegeneracy of the symplectic form on $N$.

Unless otherwise stated, we fix a faithful Fock representation whose Weyl operators are strongly continuous with respect to the Hilbert topology, and denote the representation Hilbert space by $\mathcal H$.

Let the Hamiltonian $H$ governing the time evolution be given by
\[
H=H_0+V_{\mathrm{int}},
\]
where $H_0$ is the self-adjoint free Hamiltonian and $V_{\mathrm{int}}$ is a bounded self-adjoint operator. Define the respective time evolutions by
\[
\alpha_t=\operatorname{Ad}(e^{itH}),
\qquad \alpha_t^0=\operatorname{Ad}(e^{itH_0}).
\]

To investigate whether the time evolution preserves the resolvent CCR algebra, when the free dynamics preserves this algebra, it suffices to consider whether
\[
(\alpha_t\circ\alpha_{-t}^0)(R(\lambda,f))-R(\lambda,f)
\]
belongs to the resolvent CCR algebra.

Writing $t\geq 0$, consider the Dyson expansion of $\alpha_t\circ\alpha_{-t}^0$:
\[
\begin{aligned}
&(\alpha_t\circ\alpha_{-t}^0)(R(\lambda,f))-R(\lambda,f)\\
&=i\int_0^t[\alpha_s^0(V_{\mathrm{int}}),R(\lambda,f)]\,ds\\
&\quad+i^2\int_0^t ds\int_0^s du\,
[\alpha_u^0(V_{\mathrm{int}}),[\alpha_s^0(V_{\mathrm{int}}),R(\lambda,f)]]\\
&\quad+\cdots.
\end{aligned}.
\]

The integrals are defined as strong operator integrals. By boundedness of $V_{\mathrm{int}}$, the norm of the term of order $n$ is bounded by
\[
\frac{(2t\|V_{\mathrm{int}}\|)^n}{n!}\|R(\lambda,f)\|,
\]
and the entire expansion converges in operator norm.

If the first-order term belongs to the resolvent CCR algebra for every $A\in\mathcal R(X,\sigma)$ and every $t\geq0$, then all higher-order terms also belong to it. Indeed, by partitioning the time interval, the higher-order terms can be approximated in operator norm by finite sums of compositions of the bounded derivations
\[
D_{a,b}(A):=i\int_a^b[\alpha_s^0(V_{\mathrm{int}}),A]\,ds,
\]
where $0\le a\le b\le t$.

Since the resolvent CCR algebra is generated by $R(\lambda,f)$, the Leibniz rule and norm continuity imply that it suffices to establish membership of the first-order term for the generators $R(\lambda,f)$.

First, for $\lambda>0$, the resolvent can be expressed as
\[
R(\lambda,f)=-i\int_0^\infty e^{-\lambda s}W(-sf)\,ds.
\]

To explain the motivation for introducing measure-averaged operators, consider the case in which the interaction is given by
\[
V_{\mathrm{int}}=V(\phi(g)),\qquad g\in X,
\]
where $V\in C_0(\mathbb R)$ is real-valued. Assume also that the free dynamics is induced by a strongly continuous group $T_t$ of linear symplectic transformations, i.e.,
\[
\alpha_t^0(W(f))=W(T_tf).
\]

In this case,
\[
\int_0^t\alpha_s^0(V_{\mathrm{int}})\,ds
=\int_0^t V(\phi(T_sg))\,ds.
\]

Pushing the time integral forward to a measure on $X$ by the map $s\mapsto T_sg$, we obtain
\[
\int_0^t\alpha_s^0(V_{\mathrm{int}})\,ds
=\int_X V(\phi(f))\,d\mu(f),
\]
where $\mu$ is the pushforward of Lebesgue measure on the interval $[0,t]$.

Thus, for a general finite complex Borel measure $\mu$ and $V\in C_0(\mathbb R)$, consider
\[
C_\mu(V):=\int_X V(\phi(f))\,d\mu(f).
\]

The integral is defined as a strong operator integral. Strong continuity of the Weyl operators and functional calculus imply that the integrand is strongly continuous, and
\[
\|C_\mu(V)\|\leq\|V\|_\infty|\mu|(X).
\]

In what follows, we examine the properties of the measure-averaged operators $C_\mu(V)$ and consider an extension of the resolvent CCR algebra containing them.

\end{definition}

\begin{definition}[Concentration of a measure]
\label{res:2.2}
For a finite complex Borel measure $\mu$ on $X$ and a Borel set $E\subseteq X$, if
\[
|\mu|(X\setminus E)=0
\]
holds, we say that $\mu$ is concentrated on $E$. Here $|\mu|$ denotes the total variation measure of $\mu$. Equivalently, the restriction measure $\mu|_E(A):=\mu(A\cap E)$ satisfies $\mu=\mu|_E$. Note that $E$ need not be closed.

\end{definition}

\begin{lemma}[Finite-dimensional measure averages]
\label{res:2.3}
Let $X$ be a separable real Hilbert space equipped with a strong symplectic form $\sigma$, and let $E$ be a finite-dimensional subspace of $X$. Take a finite complex Borel measure $\mu$ concentrated on $E$. For every $V\in C_0(\mathbb R)$,
\[
C_\mu(V)\in\mathcal R_E
\]
holds.

Here we do not assume nondegeneracy of the symplectic form on $E$, and $\mathcal R_E$ denotes the unital subalgebra generated by the resolvents in the directions of $E$ in the fixed representation.

\end{lemma}

\begin{proof}

Using the total variation measure, we first reduce to the case of measures with bounded support. For $R>0$, set
\[
E_R=\{f\in E\mid\|f\|_X\leq R\}
\]
and let $\mu_R=\mu|_{E_R}$. Then
\[
\begin{aligned}
\|C_\mu(V)-C_{\mu_R}(V)\|
&\leq\int_{X\setminus E_R}\|V(\phi(f))\|\,d|\mu|(f)\\
&\leq\|V\|_\infty|\mu|(E\setminus E_R)\longrightarrow0
\end{aligned}
\]
holds as $R\to\infty$. By norm closedness of the resolvent CCR algebra, we may therefore assume henceforth that $\mu$ has bounded support.

Next, decompose the finite complex Borel measure $\mu$ as
\[
\mu=\sum_j\mu_j,\qquad |\mu|(E)=\sum_j|\mu_j|(E).
\]

First remove the restriction to the zero-dimensional subspace. For the remaining measure, separate the restrictions to subspaces of positive total variation in order of increasing dimension.

By repeating this procedure, at each stage the intersection of distinct subspaces of the same dimension is already null for the remaining measure. Thus, by finiteness of the total variation, there are at most countably many subspaces of the same dimension with positive total variation. Removing the restriction to their countable union at each stage leaves a measure whose total variation vanishes on all subspaces of that dimension or less.

Since $E$ is finite-dimensional, after finitely many decomposition steps we obtain components $\mu_j$, each concentrated on some subspace $L_j\subseteq E$ and satisfying, for every proper linear subspace $L'\subsetneq L_j$,
\[
|\mu_j|(L')=0.
\]

The decomposed measures are summable in total variation norm.

Take a finite-dimensional nondegenerate symplectic subspace $Y$ such that $E\subseteq Y\subseteq X$ and use Weyl quantization. By the Stone--von Neumann theorem \cite[Theorem 4]{ref:15}, the regular Weyl representation restricted to $Y$ is unitarily equivalent to a multiple of the Schrödinger representation. Hence the operator norm estimates for finite-dimensional Weyl quantization apply directly.

Let $L=L_j\subseteq E\subseteq Y$ and consider the measure component $\mu_j$ concentrated on $L$. Since the zero-dimensional component gives a scalar operator, we assume $\dim L>0$ below. For a Schwartz function $V\in\mathcal S(\mathbb R)$, the Weyl symbol corresponding to $C_{\mu_j}(V)$ is given by
\[
s(f):=\int_L V(\sigma(g,f))\,d\mu_j(g),\qquad f\in Y.
\]

Put $L^{\sigma_Y}:=Y\cap L^\sigma$. Then $s(f+h)=s(f)$ holds for every $h\in L^{\sigma_Y}$. Choose a linear complement $Z$ of $L^{\sigma_Y}$, so that
\[
Y=L^{\sigma_Y}\oplus Z.
\]

The Weyl symbol $s$ is then a function on the quotient space $Y/L^{\sigma_Y}$, which can be identified with a function on $Z$.

Let $u_1,\ldots,u_m$ be a basis of $Z$. For every multi-index $\beta=(\beta_1,\ldots,\beta_m)$,
\[
\partial^\beta s(f)=\int_L V^{(|\beta|)}(\sigma(g,f))\prod_{\ell=1}^m\sigma(g,u_\ell)^{\beta_\ell}\,d\mu_j(g)
\]
holds. Since $\mu_j$ has bounded support, differentiation under the integral is justified.

Next, consider any sequence $(f_k)\subset Z$ satisfying $\|f_k\|\to\infty$. Since $Z$ is finite-dimensional, by passing to a subsequence we may assume that
\[
\frac{f_k}{\|f_k\|}\longrightarrow f_*,\qquad \|f_*\|=1.
\]

Since $Z\cap L^{\sigma_Y}=\{0\}$, we have $f_*\notin L^{\sigma_Y}$. Hence
\[
L_*:=\{g\in L\mid\sigma(g,f_*)=0\}
\]
is a proper linear subspace of $L$. The decomposition of the measure implies $|\mu_j|(L_*)=0$.

For every $g\in L\setminus L_*$,
\[
\frac{\sigma(g,f_k)}{\|f_k\|}\longrightarrow\sigma(g,f_*)\neq0
\]
and hence $|\sigma(g,f_k)|\to\infty$. Since $V$ is a Schwartz function, for every $\beta$,
\[
V^{(|\beta|)}(\sigma(g,f_k))\longrightarrow0
\]
holds. Moreover, boundedness of the support of the measure provides an integrable majorant for the integrand independent of $k$. The dominated convergence theorem therefore gives $\partial^\beta s(f_k)\to0$.

This argument applies to any sequence tending to infinity. If vanishing at infinity failed, one could choose a sequence along which the absolute value is bounded below by a positive constant, but the above argument applied to a subsequence would yield a contradiction. Thus, for every multi-index $\beta$,
\[
\partial^\beta s\in C_0(Z)
\]
holds.

Choose a smooth cutoff function $\chi\in C_c^\infty(Z)$ on $Z$ such that
\[
0\leq\chi\leq1,\qquad \chi(f)=1\quad(\|f\|\leq1)
\]
and put $s_R(f):=\chi(f/R)s(f)$ for every $R>0$. Then
\[
s_R\in C_c^\infty(Z)\subseteq\mathcal S(Z).
\]

By the Leibniz rule, for every multi-index $\beta$,
\[
\begin{aligned}
\partial^\beta(s-s_R)(f)
&=(1-\chi(f/R))\partial^\beta s(f)\\
&\quad-\sum_{0<\gamma\leq\beta}\binom{\beta}{\gamma}R^{- |\gamma |}
(\partial^\gamma\chi)(f/R)(\partial^{\beta-\gamma}s)(f)
\end{aligned}
\]
holds. For the first term, since $\partial^\beta s\in C_0(Z)$,
\[
\begin{aligned}
\|(1-\chi(\cdot/R))\partial^\beta s\|_\infty
&\leq\sup_{\|f\|\geq R}|\partial^\beta s(f)|\\
&\longrightarrow0
\end{aligned}.
\]

The second term also converges uniformly to zero by boundedness of the derivatives and $R^{-|\gamma|}\to0$. Thus, for every multi-index $\beta$,
\[
\|\partial^\beta(s-s_R)\|_\infty\longrightarrow0
\]
holds.

Let $p:Y\to Z$ be the projection associated with the linear direct sum decomposition $Y=L^{\sigma_Y}\oplus Z$. Denote the pullbacks to $Y$ by $\widetilde s=s\circ p$ and $\widetilde s_R=s_R\circ p$. Since $p$ is a fixed linear map, the chain rule implies, for every multi-index $\alpha$,
\[
\begin{aligned}
\|\partial^\alpha(\widetilde s-\widetilde s_R)\|_\infty
&\leq C_{\alpha,p}\sum_{|\beta|=|\alpha|}\|\partial^\beta(s-s_R)\|_\infty\\
&\longrightarrow0
\end{aligned}.
\]

Identify the finite-dimensional nondegenerate symplectic space $Y$ with $\mathbb R^{2n}$ and define Weyl quantization by
\[
\begin{aligned}
(\operatorname{Op}^W(b)\psi)(x)
&=\frac{1}{(2\pi)^n}\int_{\mathbb R^n}\int_{\mathbb R^n}
 e^{i\langle x-y,\xi\rangle}\\
&\quad\times b\left(\frac{x+y}{2},\xi\right)\psi(y)\,dy\,d\xi
\end{aligned}.
\]

For general bounded smooth symbols, the expression is interpreted as an oscillatory integral. The symplectic coordinates and the Schrödinger representation are chosen with the convention
\[
\operatorname{Op}^W(e^{i\sigma(g,\cdot)})=W(g).
\]

We omit the tensor product with the identity on the multiplicity space. With this convention, Fourier inversion for $V$ and spectral calculus give $C_{\mu_j}(V)=\operatorname{Op}^W(\widetilde s)$. The equality can also be verified using weak integrals against Schwartz test vectors.

By the Calderón--Vaillancourt theorem \cite{ref:14}, there exist a finite integer $N$ and a constant $C_Y$ such that
\[
\begin{aligned}
\|\operatorname{Op}^W(\widetilde s)-\operatorname{Op}^W(\widetilde s_R)\|
&\leq C_Y\sum_{|\alpha|\leq N}\|\partial^\alpha(\widetilde s-\widetilde s_R)\|_\infty\\
&\longrightarrow0
\end{aligned}.
\]

Next, let $e_1,\ldots,e_d$ be a basis of $L$. The quotient space $Y/L^{\sigma_Y}$ is linearly isomorphic to
\[
f+L^{\sigma_Y}\longmapsto(\sigma(e_1,f),\ldots,\sigma(e_d,f))
\]
$\mathbb R^d$ under this map. Using this isomorphism, identify the Schwartz symbol $s_R$ on the quotient with a Schwartz function $b_R$ on $\mathbb R^d$. By Fourier inversion,
\[
\widetilde s_R(f)=\int_{\mathbb R^d}\widehat b_R(t)
e^{i\sigma(\sum_{j=1}^dt_je_j,f)}\,dt,
\]
where the normalization constants of the Fourier transform are absorbed into $\widehat b_R$.

By the definition of Weyl quantization,
\[
\operatorname{Op}^W(\widetilde s_R)
=\int_{\mathbb R^d}\widehat b_R(t)W\left(\sum_{j=1}^dt_je_j\right)dt.
\]

Moreover, the Weyl relations yield
\[
W\left(\sum_{j=1}^dt_je_j\right)=
e^{\frac{i}{2}\sum_{j<k}t_jt_k\sigma(e_j,e_k)}
\prod_{j=1}^d W(t_je_j).
\]

Put
\[
h(t):=\widehat b_R(t)e^{\frac{i}{2}\sum_{j<k}t_jt_k\sigma(e_j,e_k)}.
\]

Since $\widehat b_R$ is a Schwartz function and the Weyl phase factor has modulus one, $h\in L^1(\mathbb R^d)$.
\[
B(h):=\int_{\mathbb R^d}h(t)\prod_{j=1}^dW(t_je_j)\,dt.
\]

Approximate $h$ by finite sums of tensor products of one-dimensional Schwartz functions,
\[
h_n(t)=\sum_{k=1}^{N_n}\prod_{j=1}^d h_{k,j}^{(n)}(t_j)
\]
in the $L^1$ norm.

Since products of Weyl operators are unitary,
\[
\|B(h)-B(h_n)\|\leq\|h-h_n\|_{L^1}\longrightarrow0
\]
holds. By norm closedness of the resolvent CCR algebra, it therefore suffices to show that $B(h_n)$ belongs to $\mathcal R_L$.

For each $h_{k,j}^{(n)}$, the spectral theorem yields
\[
\begin{aligned}
\int_{\mathbb R}h_{k,j}^{(n)}(t)W(te_j)\,dt
&=\int_{\mathbb R}h_{k,j}^{(n)}(t)e^{it\phi(e_j)}\,dt\\
&=\widehat h_{k,j}^{(n)}(\phi(e_j))
\end{aligned},
\]
where the Fourier transform convention uses the exponential $e^{itx}$. Since $h_{k,j}^{(n)}$ is a Schwartz function,
\[
\widehat h_{k,j}^{(n)}\in\mathcal S(\mathbb R)\subset C_0(\mathbb R).
\]

By the Stone--Weierstrass theorem, these functions of field operators can be approximated in operator norm by elements of the algebra generated by the resolvents $R(\lambda,e_j)$.

Hence, by Fubini's theorem,
\[
\begin{aligned}
 B(h_n)&=\sum_{k=1}^{N_n}\prod_{j=1}^d
\widehat h_{k,j}^{(n)}(\phi(e_j))\\
&\in\mathcal R_L
\end{aligned}.
\]

The norm convergence of the density and cutoff approximations implies $C_{\mu_j}(V)\in\mathcal R_L$.

For a general $V\in C_0(\mathbb R)$, approximate uniformly by Schwartz functions $V_n$.
\[
\|C_{\mu_j}(V)-C_{\mu_j}(V_n)\|
\leq\|V-V_n\|_\infty|\mu_j|(L_j)\longrightarrow0,
\]
so norm closedness of the resolvent CCR algebra yields $C_{\mu_j}(V)\in\mathcal R_E$. Note that the zero-dimensional component is a scalar operator. Furthermore,
\[
\begin{aligned}
\sum_j\|C_{\mu_j}(V)\|
&\leq\|V\|_\infty\sum_j|\mu_j|(E)\\
&=\|V\|_\infty|\mu|(E)
\end{aligned},
\]
so the sum of the components converges in operator norm. Thus,
\[
C_\mu(V)=\sum_jC_{\mu_j}(V)\in\mathcal R_E.
\]

Finally, removing the bounded-support truncation establishes the assertion for general finite complex Borel measures as well.
\end{proof}

\begin{remark}[Dynamical invariance in finite volume]
Let $E$ be a finite-dimensional symplectic subspace. Consider a free Hamiltonian whose dynamics is given by a symplectic transformation group $T_t$ satisfying $T_tE=E$:
\[
\alpha_t^0(R(\lambda,f))=R(\lambda,T_tf).
\]

Here the free Hamiltonian is denoted by $H_0$. If the interaction is given by
\[
V_{\mathrm{int}}=\sum_{j=1}^N V_j(\phi(g_j)),\qquad g_j\in E,\quad V_j\in C_0(\mathbb R)
\]
and every $V_j$ is real-valued, then the preceding lemma gives
\[
\int_0^t\alpha_s^0(V_{\mathrm{int}})\,ds\in\mathcal R_E.
\]

Thus, by the Dyson expansion, the time evolution determined by $H=H_0+V_{\mathrm{int}}$ preserves the finite-volume resolvent CCR algebra.

Membership of finite-dimensional measure averages is a basic result shared with our previous paper \cite{ref:23}. This argument applies to bounded field potentials in the oscillator systems of Buchholz--Grundling \cite[Propositions 6.1 and 7.1 (i)]{ref:12} and Kanda--Matsui \cite[Section 3.1]{ref:24}. We treat bounded perturbations here; unbounded potentials require a separate argument.

\end{remark}

\begin{lemma}[Decomposition into finite-dimensional concentration and diffuse components]
\label{res:2.4}
Every finite complex Borel measure $\mu$ on $X$ uniquely decomposes as
\[
\mu=\mu_{\mathrm{fin}}+\mu_d,
\]
where $|\mu_{\mathrm{fin}}|$ is concentrated on a countable union of finite-dimensional subspaces, and $|\mu_d|(E)=0$ holds for every finite-dimensional subspace $E\subseteq X$. Moreover,
\[
|\mu|=|\mu_{\mathrm{fin}}|+|\mu_d|
\]
holds.

\end{lemma}

\begin{proof}

Let $\mathfrak F(X)$ denote the family of all finite-dimensional subspaces, and put
\[
m=\sup_{E\in\mathfrak F(X)}|\mu|(E).
\]

Choose a sequence of finite-dimensional subspaces $(L_n)$ satisfying $|\mu|(L_n)\to m$. Replacing $L_n$ by $L_1+\cdots+L_n$ if necessary, we may assume $L_n\subseteq L_{n+1}$. Setting
\[
L=\bigcup_{n=1}^{\infty}L_n,
\]
continuity of measures from below gives $|\mu|(L)=m$. Define
\[
\mu_{\mathrm{fin}}=\mu|_L,\qquad \mu_d=\mu|_{X\setminus L}.
\]

For any finite-dimensional subspace $E\subseteq X$, $L_n+E$ is also finite-dimensional, and $|\mu|(L_n+E)\leq m$. Thus,
\[
m=|\mu|(L)\leq |\mu|(L\cup E)\leq |\mu|(L+E)\leq m.
\]

The last inequality follows from continuity of measures from below applied to $L+E=\bigcup_n(L_n+E)$. Hence $|\mu_d|(E)=|\mu|(E\setminus L)=0$.

If another decomposition $\mu=\widetilde\mu_{\mathrm{fin}}+\widetilde\mu_d$ exists, then
\[
\mu_{\mathrm{fin}}-\widetilde\mu_{\mathrm{fin}}=\widetilde\mu_d-\mu_d.
\]

The left-hand side is concentrated on a countable union of finite-dimensional subspaces, whereas the total variation of the right-hand side vanishes on every finite-dimensional subspace. Both sides are therefore zero measures, proving uniqueness.

Furthermore, $\mu_{\mathrm{fin}}$ and $\mu_d$ are mutually singular since they are concentrated on $L$ and $X\setminus L$, respectively. Hence $|\mu|=|\mu_{\mathrm{fin}}|+|\mu_d|$. In particular,
\[
\|\mu\|_{\mathrm{TV}}=\|\mu_{\mathrm{fin}}\|_{\mathrm{TV}}+\|\mu_d\|_{\mathrm{TV}}.
\]

\end{proof}

\begin{lemma}
\label{res:2.5}
For a finite positive Borel measure $\rho$ on $X$ and a closed linear subspace $N\subseteq X$, there exists a continuous linear functional $h\in X^*$ satisfying $h|_N=0$ and $h(f)\neq0$ for $\rho$-almost every $f\in X\setminus N$.

\end{lemma}

\begin{proof}

The case $N=X$ is trivial. Choose an orthonormal basis $(e_n)$ of $N^\perp$ and, for $t\in(0,1)$, define
\[
h_t(f)=\sum_{n=1}^{\infty}t^n\langle e_n,f\rangle.
\]

If $N^\perp$ is finite-dimensional, the sum is finite. Each $h_t$ is a continuous linear functional satisfying $h_t|_N=0$.

For every $f\in X\setminus N$, $t\mapsto h_t(f)$ is a real analytic function that is not identically zero. Its zero set therefore has Lebesgue measure zero. By Tonelli's theorem,
\[
\begin{aligned}
&\int_0^1\rho(\{f\in X\setminus N\mid h_t(f)=0\})\,dt\\
&=\int_{X\setminus N}\int_0^1\mathbf{1}_{\{h_t(f)=0\}}\,dt\,d\rho(f)\\
&=0.
\end{aligned}.
\]

Hence, for almost every $t\in(0,1)$,
\[
\rho(\{f\in X\setminus N\mid h_t(f)=0\})=0.
\]

Fix such a value of $t$ and take $h=h_t$.
\end{proof}

\begin{definition}[Measure-averaged extension of the CCR algebra]
\label{res:2.6}
Let $M(X)$ be the set of all finite complex Borel measures on $X$.
\[
\mathcal M=C^*(\mathcal R\cup\{C_\mu(V)\mid\mu\in M(X),\ V\in C_0(\mathbb R)\})
\]
is called the measure-averaged extension of the CCR algebra. For a closed linear subspace $N\subseteq X$, define
\[
\begin{aligned}
\mathcal M_N=C^*(&\mathcal R_N\cup\{C_\mu(V)\mid\mu\in M(X),\\
&|\mu|(X\setminus N)=0,\ V\in C_0(\mathbb R)\})
\end{aligned}
\]
to be the unital $C^*$-subalgebra generated by $\mathcal R_N$ and measure-averaged operators for measures concentrated on $N$.

\end{definition}

\begin{theorem}
\label{res:2.7}
For every closed linear subspace $N$ of $X$, there exists a unique unital surjective $*$-homomorphism
\[
P_N:\mathcal M\longrightarrow\mathcal M_N
\]
satisfying the following properties.

For every $\mu\in M(X)$ and $V\in C_0(\mathbb R)$,
\[
P_N(C_\mu(V))=C_{\mu|_N}(V).
\]

For every $f\in X$ and $\lambda\in\mathbb R\setminus\{0\}$,
\[
P_N(R(\lambda,f))=\mathbf{1}_N(f)R(\lambda,f).
\]

Furthermore, for any closed linear subspaces $N_1,N_2\subseteq X$,
\[
P_{N_1}\circ P_{N_2}=P_{N_1\cap N_2}
\]
holds. Here we identify each $\mathcal M_N$ with a subalgebra of $\mathcal M$.

\end{theorem}

\begin{proof}

Fix generators $A_1,\ldots,A_n\in\mathcal M$ and a noncommutative polynomial in them and their adjoints,
\[
A=p(A_1,\ldots,A_n,A_1^*,\ldots,A_n^*).
\]

Let $\mu_1,\ldots,\mu_k$ denote the finite complex Borel measures appearing in these generators, and let $f_1,\ldots,f_l$ denote the directions of the resolvents. Define the finite positive Borel measure
\[
\rho=\sum_{j=1}^k|\mu_j|+\sum_{j=1}^l\delta_{f_j}.
\]

Applying Lemma 2.5 to $\rho$ gives $h\in X^*$ satisfying $h|_N=0$ and $h(f)\neq0$ for $\rho$-almost every $f\in X\setminus N$.

By strong symplecticity,
\[
h(f)=-\sigma(z,f),\qquad f\in X
\]
holds for some $z\in X$. Put $U_r=W(rz)$. The Weyl relations give
\[
U_r\phi(f)U_r^*=\phi(f)+rh(f)I.
\]

Thus, by functional calculus,
\[
U_rV(\phi(f))U_r^*=V(\phi(f)+rh(f)I).
\]

Since $V\in C_0(\mathbb R)$, if $h(f)\neq0$, the spectral theorem and the dominated convergence theorem give
\[
\mathrm{s}^*\!-\!\lim_{r\to\infty}V(\phi(f)+rh(f)I)=0.
\]

On the other hand, if $f\in N$, then $h(f)=0$. Consequently, for $\rho$-almost every $f\in X$,
\[
\mathrm{s}^*\!-\!\lim_{r\to\infty}U_rV(\phi(f))U_r^*=\mathbf{1}_N(f)V(\phi(f)).
\]

For any vector $\psi\in\mathcal H$,
\[
\begin{aligned}
&\lim_{r\to\infty}\|(U_rC_\mu(V)U_r^*-C_{\mu|_N}(V))\psi\|\\
&\leq\lim_{r\to\infty}\int_{X\setminus N}\|V(\phi(f)+rh(f)I)\psi\|\,d|\mu|(f)\\
&=0.
\end{aligned}.
\]

The last equality follows from dominated convergence, since the integrand converges to zero $|\mu|$-almost everywhere and
\[
\begin{aligned}
&\int_{X\setminus N}\|V(\phi(f)+rh(f)I)\psi\|\,d|\mu|(f)\\
&\leq\|V\|_\infty\|\psi\|\,|\mu|(X\setminus N)<\infty
\end{aligned}.
\]

The same argument applies to adjoints, since $C_\mu(V)^*=C_{\overline\mu}(\overline V)$. Therefore,
\[
\mathrm{s}^*\!-\!\lim_{r\to\infty}U_rC_\mu(V)U_r^*=C_{\mu|_N}(V).
\]

For the resolvents, take $V(x)=(i\lambda-x)^{-1}\in C_0(\mathbb R)$. Since the Dirac measure of each direction is included in $\rho$,
\[
\mathrm{s}^*\!-\!\lim_{r\to\infty}U_rR(\lambda,f)U_r^*=\mathbf{1}_N(f)R(\lambda,f)
\]
holds for each direction of the fixed generators.

From the preceding argument, for every generator $A_j$,
\[
A_j'=\mathrm{s}^*\!-\!\lim_{r\to\infty}U_rA_jU_r^*\in\mathcal M_N
\]
exists. Since $U_r$ is unitary, $\|U_rA_jU_r^*\|=\|A_j\|$ holds. Multiplication and taking adjoints are continuous in the strong* operator topology on bounded sets, so
\[
\begin{aligned}
&\mathrm{s}^*\!-\!\lim_{r\to\infty}U_rAU_r^*\\
&=p(A_1',\ldots,A_n',(A_1')^*,\ldots,(A_n')^*)\in\mathcal M_N
\end{aligned}.
\]

In particular, by lower semicontinuity of the operator norm in the strong operator topology,
\begin{equation}
\begin{aligned}
&\|p(A_1',\ldots,A_n',(A_1')^*,\ldots,(A_n')^*)\|\\
&\leq\liminf_{r\to\infty}\|U_rAU_r^*\|=\|A\|.\end{aligned}.
\tag{2.1}
\label{eq:2.1}
\end{equation}

By (2.1), the formula
\[
P_N(A)=p(A_1',\ldots,A_n',(A_1')^*,\ldots,(A_n')^*)
\]
defines a map independent of the polynomial expression and satisfying $\|P_N(A)\|\leq\|A\|$. Indeed, apply (2.1) to the difference of two expressions. Because the same Weyl conjugation can be chosen simultaneously for any finite collection of generators, this map is a unital $*$-homomorphism on polynomials.

By norm density and norm continuity, it thus extends uniquely to a unital $*$-homomorphism $P_N:\mathcal M\to\mathcal M_N$. Moreover, since it fixes the generators of $\mathcal M_N$,
\[
P_N|_{\mathcal M_N}=\mathrm{id}_{\mathcal M_N},
\]
which proves surjectivity.

Next, for measure-averaged operators,
\[
\begin{aligned}
P_{N_1}P_{N_2}(C_\mu(V))
&=C_{(\mu|_{N_2})|_{N_1}}(V)\\
&=C_{\mu|_{N_1\cap N_2}}(V)\\
&=P_{N_1\cap N_2}(C_\mu(V))
\end{aligned}.
\]

For resolvents, the same composition law follows by multiplying the indicator functions. By density, it holds on all of $\mathcal M$.
\end{proof}

\begin{remark}
In particular, if $E$ is finite-dimensional, Lemma 2.3 gives
\[
\mathcal M_E=\mathcal R_E.
\]

\end{remark}

\begin{remark}[Weyl translations in a fixed direction]
In particular, for any $z\in X$, put $N=\ker\sigma(z,\cdot)$. The above proof then applies with the same $U_r=W(rz)$. Hence, for every $A\in\mathcal M$,
\begin{equation}
\mathrm{s}^*\!-\!\lim_{r\to\infty}W(rz)AW(rz)^*=P_N(A).
\tag{2.2}
\label{eq:2.2}
\end{equation}

\end{remark}

\subsection{Algebraic structure of the extended CCR algebra}\label{sec:2.2}

\begin{theorem}
\label{res:2.8}
Let the family of all finite-dimensional subspaces of $X$ be denoted by
\[
\mathfrak F(X)=\{E\leq X\mid\dim E<\infty\},
\]
regarded as a directed set ordered by inclusion. Here $E\leq X$ denotes the linear subspace relation. For every $A\in\mathcal M$, the limit of the net $(P_E(A))_{E\in\mathfrak F(X)}$,
\[
P_{\mathrm{fin}}(A):=\lim_{E\in\mathfrak F(X)}P_E(A)
\]
exists in operator norm. Moreover, $P_{\mathrm{fin}}$ is a unital surjective $*$-homomorphism $P_{\mathrm{fin}}:\mathcal M\to\mathcal R$ satisfying
\[
P_{\mathrm{fin}}|_{\mathcal R}=\mathrm{id}_{\mathcal R},\qquad
P_{\mathrm{fin}}(C_\mu(V))=C_{\mu_{\mathrm{fin}}}(V).
\]

\end{theorem}

\begin{proof}

For a measure-average generator, since $\mu_d|_E=0$,
\[
\|P_E(C_\mu(V))-C_{\mu_{\mathrm{fin}}}(V)\|
\leq\|V\|_\infty|\mu_{\mathrm{fin}}|(X\setminus E).
\]

By Lemma 2.4, $\mu_{\mathrm{fin}}$ is concentrated on the union of an increasing sequence $L_1\subseteq L_2\subseteq\cdots$ of finite-dimensional subspaces. Thus, for every $\varepsilon>0$, taking $n$ sufficiently large gives, for $E\supseteq L_n$,
\[
|\mu_{\mathrm{fin}}|(X\setminus E)\leq|\mu_{\mathrm{fin}}|(X\setminus L_n)<\varepsilon.
\]

Hence $\lim_E|\mu_{\mathrm{fin}}|(X\setminus E)=0$.

On the other hand, for a resolvent generator, fixing any $f\in X$ gives $P_E(R(\lambda,f))=R(\lambda,f)$ for all $E$ satisfying $E\supseteq\operatorname{span}\{f\}$.

The net therefore converges in norm on each generator. Since each $P_E$ is contractive, convergence on polynomials and norm density imply norm convergence on all of $\mathcal M$. Furthermore, the norm limit preserves products and adjoints, so $P_{\mathrm{fin}}$ is a unital $*$-homomorphism.

In finite dimensions, $P_E(A)\in\mathcal M_E=\mathcal R_E\subseteq\mathcal R$ holds, and hence $P_{\mathrm{fin}}(A)\in\mathcal R$ follows from norm closedness of $\mathcal R$. As the map also fixes the resolvent generators and their polynomials, $P_{\mathrm{fin}}|_{\mathcal R}=\mathrm{id}_{\mathcal R}$, which proves surjectivity.
\end{proof}

\begin{corollary}
\label{res:2.9}
$\mathcal J_d:=\ker P_{\mathrm{fin}}$ is the closed two-sided ideal generated by diffuse measure-averaged operators, and we obtain a split exact sequence in the sense of \cite[Definition II.8.4.16]{ref:4}:
\[
0\longrightarrow\mathcal J_d\longrightarrow\mathcal M\overset{P_{\mathrm{fin}}}{\longrightarrow}\mathcal R\longrightarrow0.
\]

\end{corollary}

\begin{proof}

Let $I$ be the closed two-sided ideal generated by diffuse measure-averaged operators. By Theorem 2.8, $I\subseteq\ker P_{\mathrm{fin}}$. For the quotient map $q:\mathcal M\to\mathcal M/I$,
\[
q(C_\mu(V))=q(C_{\mu_{\mathrm{fin}}}(V))\in q(\mathcal R),
\]
so $\mathcal M/I$ is generated by $q(\mathcal R)$.

Moreover, $P_{\mathrm{fin}}$ induces a $*$-homomorphism $\widetilde P_{\mathrm{fin}}:\mathcal M/I\to\mathcal R$ factoring through the quotient, with
\[
\widetilde P_{\mathrm{fin}}\circ q|_{\mathcal R}=\mathrm{id}_{\mathcal R}.
\]

Hence $q|_{\mathcal R}$ is isometric and its image is closed. Therefore $\mathcal M/I\simeq\mathcal R$, and
\[
I=\ker P_{\mathrm{fin}}=\mathcal J_d.
\]

Since the natural inclusion $\iota:\mathcal R\hookrightarrow\mathcal M$ satisfies $P_{\mathrm{fin}}\circ\iota=\mathrm{id}_{\mathcal R}$, the above exact sequence splits.
\end{proof}

\begin{remark}
By Corollary 2.9, every $A\in\mathcal M$ admits a unique decomposition
\[
A=P_{\mathrm{fin}}(A)+(A-P_{\mathrm{fin}}(A)),
\]
where
\[
P_{\mathrm{fin}}(A)\in\mathcal R,\qquad A-P_{\mathrm{fin}}(A)\in\mathcal J_d.
\]

This means that, as linear spaces, $\mathcal M=\mathcal R\mathbin{\dot{+}}\mathcal J_d$. The original resolvent CCR algebra can thus be recovered by removing the added component as an ideal.

Furthermore, for every $A\in\mathcal M$,
\[
A\in\mathcal R\quad\Longleftrightarrow\quad A=P_{\mathrm{fin}}(A).
\]

Defining the distance to the resolvent CCR algebra by
\[
\operatorname{dist}(A,\mathcal R):=\inf_{B\in\mathcal R}\|A-B\|,
\]
we obtain
\[
\frac{1}{2}\|A-P_{\mathrm{fin}}(A)\|
\leq\operatorname{dist}(A,\mathcal R)
\leq\|A-P_{\mathrm{fin}}(A)\|.
\]

Indeed, the upper bound follows by taking $B=P_{\mathrm{fin}}(A)$. For any $B\in\mathcal R$,
\[
\begin{aligned}
\|A-P_{\mathrm{fin}}(A)\|
&\leq\|A-B\|+\|P_{\mathrm{fin}}(A-B)\|\\
&\leq 2\|A-B\|
\end{aligned},
\]
which gives the lower bound. In particular, when $A\in\mathcal J_d$ and either $A\geq0$ or $A\leq0$, taking $\|A\|I/2$ or $-\|A\|I/2$ as the approximating element, respectively, gives
\[
\operatorname{dist}(A,\mathcal R)=\frac{1}{2}\|A\|.
\]

Furthermore, if the interacting dynamics $\alpha_t$ preserves $\mathcal M$ and the free dynamics $\alpha_t^0$ preserves $\mathcal R$, then proving
\[
P_{\mathrm{fin}}\circ\alpha_t=\alpha_t^0\circ P_{\mathrm{fin}}
\]
would imply, for every $A\in\mathcal R$,
\[
\alpha_t(A)-\alpha_t^0(A)\in\mathcal J_d.
\]

Under this condition, the difference between the interacting and free dynamics is described by the diffuse ideal.

\end{remark}

\begin{remark}[Nonseparability]
The resolvent CCR algebra is known to be nonseparable when $\dim X\geq2$ \cite[Theorem 5.3 (iii)]{ref:12}. Hence $\mathcal M$ is also nonseparable. For the ideal structure and dimension of the resolvent algebra, see also \cite{ref:7}.

\end{remark}

\begin{remark}[K-groups]
Since the exact sequence in Corollary 2.9 splits, split exactness of K-theory \cite{ref:3} gives
\[
K_i(\mathcal M)\cong K_i(\mathcal R)\oplus K_i(\mathcal J_d),
\qquad i=0,1.
\]

\end{remark}

\subsection{Representation independence}\label{sec:2.3}

\begin{proposition}
\label{res:2.10}
Let $(X,\sigma)$ be a separable strongly symplectic real Hilbert space with a compatible complex structure. In unital strongly continuous Weyl representations on nonzero Hilbert spaces, the Weyl integral with respect to a finite complex Borel measure $\mu$,
\[
B_\mu=\int_X W(f)\,d\mu(f)
\]
has an operator norm independent of the representation.

\end{proposition}

\begin{proof}

Take two representations $\pi_j:\mathcal W(X,\sigma)\to B(\mathcal H_j)$ ($j=1,2$) and write $B_\mu^{(j)}=\int_X\pi_j(W(f))\,d\mu(f)$. Choose an orthonormal basis for the compatible complex structure and let $P_n$ be the orthogonal projection onto the first $n$ modes. The subspaces $P_nX$ and $(I-P_n)X$ are symplectically orthogonal, and $P_n\to I$ converges strongly. The Weyl relations imply
\[
W(f)=W(P_nf)W((I-P_n)f).
\]

By the Stone--von Neumann theorem \cite[Theorem 4]{ref:15}, the restriction to the finite-dimensional subspace $P_nX$ is a multiple of the Schrödinger representation, and the representation Hilbert spaces can be written as $\mathcal H_j\simeq\mathcal H_{P_nX}\otimes\mathcal K_{j,n}$. The finite-mode Weyl operators act on the first tensor factor, generating the von Neumann algebra $B(\mathcal H_{P_nX})\otimes I$. The Weyl operators of the complement commute with these and act on the second factor.

Take an arbitrary vector state $\omega$ of the first representation and a fixed normal state $\eta$ of the second representation. Denote the reduced density operator of $\omega$ on the first factor by $\rho_{\omega,n}$, and the reduced density operator of $\eta$ on the second factor by $\rho_{\eta,n}^{\perp}$. Then
\[
\rho_{\psi_n}=\rho_{\omega,n}\otimes\rho_{\eta,n}^{\perp},
\qquad \operatorname{Tr}\rho_{\psi_n}=1
\]
defines a normal state $\psi_n$ in the second representation. Thus,
\[
\begin{aligned}
\psi_n(\pi_2(W(f)))
&=\omega(\pi_1(W(P_nf)))\eta(\pi_2(W((I-P_n)f)))\\
&\longrightarrow\omega(\pi_1(W(f))).
\end{aligned}.
\]

The last convergence follows from $P_nf\to f$, $(I-P_n)f\to0$, and strong continuity of the Weyl operators. In particular, $\pi_2(W((I-P_n)f))\to I$ converges strongly.

By the Weyl relations, Fubini's theorem, and the dominated convergence theorem for finite measures,
\[
\begin{aligned}
\omega((B_\mu^{(1)})^*B_\mu^{(1)})
&=\iint\omega(\pi_1(W(f)^*W(g)))\,d\overline\mu(f)d\mu(g)\\
&=\lim_{n\to\infty}\iint\psi_n(\pi_2(W(f)^*W(g)))\,d\overline\mu(f)d\mu(g)\\
&=\lim_{n\to\infty}\psi_n((B_\mu^{(2)})^*B_\mu^{(2)})\\
&\leq\|B_\mu^{(2)}\|^2.
\end{aligned}.
\]

Since the above holds for every vector state, $\|B_\mu^{(1)}\|\leq\|B_\mu^{(2)}\|$. Interchanging the two representations yields the reverse inequality. The strong continuity used here is not merely regularity along individual lines but strong continuity in the Hilbert topology of $X$.
\end{proof}

\begin{remark}[Von Neumann closures and operator norm inclusions]

Consider the integrated representation $\pi$ naturally constructed from a jointly strongly continuous Weyl representation $W$. Spectral calculus for the resolvents gives the Weyl unitaries, and conversely the resolvents are obtained by functional calculus of the same fields. Thus,
\[
\pi(\mathcal{R})''=\{W(f):f\in X\}''.
\]

The von Neumann algebra on the right contains each $V(\phi(f))$ and their strong integrals, hence
\[
\pi(\mathcal{R})''=\pi(\mathcal{M})''.
\]

In particular, by irreducibility of the Weyl representation, both von Neumann closures are $B(\mathcal H)$ in the fixed Fock representation. The situation is different for operator norm closures.

In the fixed Fock representation, define the algebra of elements norm continuous under Weyl conjugation by
\[
\mathcal B_W^0(\mathcal H)
=\{A\in B(\mathcal H):\lim_{z\to0}\|W(z)AW(z)^*-A\|=0\}.
\]

(where $z\to0$ is with respect to the Hilbert topology of $X$). This is a unital $C^*$-subalgebra. For such algebras in finite dimensions, see \cite[(1.4)]{ref:25} and the literature on quantum harmonic analysis \cite{ref:33}. The generalization to locally compact abelian groups in \cite{ref:18} is not directly applicable to infinite-dimensional Hilbert spaces. The Weyl relations give $W(z)\phi(f)W(z)^*=\phi(f)-\sigma(z,f)I$. By uniform continuity of $V\in C_0(\mathbb R)$ and dominated convergence for finite measures,
\[
\begin{split}
&\|W(z)C_\nu(V)W(z)^*-C_\nu(V)\|\\
&\qquad\leq\int_X\sup_{x\in\mathbb R}
|V(x-\sigma(z,f))-V(x)|\,d|\nu|(f)
\longrightarrow0.
\end{split}.
\]

Consequently, $\mathcal{M}\subseteq\mathcal B_W^0(\mathcal H)$.

This inclusion is strict. Take a nonzero $f$, choose $z\in X$ such that $\sigma(z,f)\neq0$, and put $N=\ker\sigma(z,\cdot)$. By the remark following Theorem 2.7, namely (2.2), $W(rz)AW(rz)^*\to P_N(A)$ converges in the strong* topology for every $A\in\mathcal M$. In contrast, $W(rz)W(f)W(rz)^*=e^{-ir\sigma(z,f)}W(f)$ has no strong limit. Thus $W(f)\notin\mathcal{M}$, but $W(f)\in\mathcal B_W^0(\mathcal H)$. Furthermore, choosing two sequences of $r\to+\infty$ for which the phase factors are $+1$ and $-1$, respectively, lower semicontinuity of the norm under strong convergence yields
\[
\|W(f)-A\|\geq
\max\{\|W(f)-P_N(A)\|,\|-W(f)-P_N(A)\|\}\geq1.
\]

Since $A=0$ is also admissible, $\operatorname{dist}(W(f),\mathcal{M})=1$.

Moreover, the spectral projection $\mathbf1_{[0,\infty)}(\phi(f))$ of $\phi(f)$ changes by one in norm under arbitrarily small nonzero Weyl shifts (the spectrum of $\phi(f)$ is $\mathbb R$). Hence it does not belong to $\mathcal B_W^0(\mathcal H)$. In infinite dimensions, a nonzero average with respect to an infinite-rank Gaussian measure assigning zero mass to finite-dimensional subspaces and the positive function $e^{-x^2}$ belongs to $\mathcal{J}_d$. Consequently,
\[
\mathcal{R}\subsetneq\mathcal{M}\subsetneq\mathcal B_W^0(\mathcal H)
\subsetneq B(\mathcal H).
\]

These inclusions are consistent with equality of the von Neumann closures. Note also that norm continuity under Weyl conjugation and point-norm continuity of the time evolution are distinct conditions.

\end{remark}

\section{Dynamical invariance under time averaging and bounded perturbations}\label{sec:3}

In this section, we investigate which dynamical systems preserve the measure-averaged extension of the CCR algebra. In particular, we consider a free Hamiltonian $H_0$ and a strongly continuous linear symplectic group $T_t$ giving free dynamics with $\alpha_t^0(W(f))=W(T_tf)$, and discuss the extent to which dynamical invariance persists under perturbations.

For a finite complex Borel measure $\mu$ and $r>0$, let $(d_r)_*\mu(A)=\mu(r^{-1}A)$ be the pushforward by $d_r(f)=rf$. Denoting the total variation norm by $\|\mu\|_{\mathrm{TV}}=|\mu|(X)$, define
\[
\mathfrak S=\{\mu\in M(X):\|(d_r)_*\mu-\mu\|_{\mathrm{TV}}\to0\ (r\to1,\ r>0)\},
\]
also written $\mathfrak S(X)$ when needed. Define the twisted convolution \cite{ref:22} corresponding to the Weyl relations by
\[
(\mu*_\sigma\nu)(A)=\iint 1_A(f+g)e^{-i\sigma(f,g)/2}d\mu(f)d\nu(g).
\]

Let $\mu^*(A)=\overline{\mu(-A)}$ denote the measure corresponding to taking adjoints. Fubini's theorem and the Weyl relations give $B_\mu B_\nu=B_{\mu*_\sigma\nu}$ and $B_\mu^*=B_{\mu^*}$.

\begin{theorem}
\label{res:3.1}
\[
\mathcal M=\overline{\{B_\mu:\mu\in\mathfrak S\}}^{\|\cdot\|}.
\]

\end{theorem}

\begin{proof}

For a Schwartz function $V$, $C_\nu(V)$ is the Weyl integral of the pushforward of the Fourier density $\widehat V(s)ds\otimes\nu$ by $(s,f)\mapsto sf$ (Fourier normalization constants are absorbed into the density). Continuity of dilations on the one-dimensional space $L^1$ implies that this measure belongs to $\mathfrak S$. Explicitly, the dilation of the density $h$ is $r^{-1}h(s/r)$, and the total variation distance is bounded by $\|\nu\|_{\mathrm{TV}}\|r^{-1}h(\cdot/r)-h\|_1$. A general $V\in C_0(\mathbb R)$ can be uniformly approximated by Schwartz functions, giving operator norm approximations of the measure averages. Since resolvents are also of the form $C_{\delta_f}(V)$, these generators are included. The space $\mathfrak S$ is a closed linear space, closed under reflection combined with conjugation and under twisted convolution. Setting $D_r\mu=(d_r)_*\mu$, the latter property follows from
\[
\begin{aligned}
\|D_r(\mu*_\sigma\nu)-\mu*_\sigma\nu\|_{\mathrm{TV}}
&\le \iint |e^{-ir^2\sigma(f,g)/2}-e^{-i\sigma(f,g)/2}|\,d|\mu|(f)d|\nu|(g)\\
&\quad+\|D_r\mu-\mu\|_{\mathrm{TV}}\|\nu\|_{\mathrm{TV}}
+\|\mu\|_{\mathrm{TV}}\|D_r\nu-\nu\|_{\mathrm{TV}}.
\end{aligned}.
\]

Apply dominated convergence to the first term and the defining condition to the remaining terms. Associativity of multiplication and compatibility with the involution follow from Fubini's theorem for product measures on standard Borel spaces and the cocycle identity for the Weyl phases. The space also contains $\delta_0$. This proves one inclusion.

Conversely, average $\mu\in\mathfrak S$ using a nonnegative smooth approximate identity $h_\varepsilon$ concentrated near $r=1$. Here $h_\varepsilon\in C_c^\infty((0,\infty))$ has integral one and support shrinking to $1$ as $\varepsilon\to0$. Since $r\mapsto D_r\mu$ is continuous in total variation, the Bochner integral $\mu_\varepsilon=\int h_\varepsilon(r)(d_r)_*\mu\,dr\to\mu$ converges in total variation.
\[
\|\mu_\varepsilon-\mu\|_{\mathrm{TV}}\le\int h_\varepsilon(r)\|D_r\mu-\mu\|_{\mathrm{TV}}dr\longrightarrow0.
\]

Here $B_{\mu_\varepsilon}=C_\mu(V_\varepsilon)$, and $V_\varepsilon(x)=\int h_\varepsilon(r)e^{irx}dr$ is a Schwartz function. The conclusion follows from $\|B_\mu\|\le\|\mu\|_{\mathrm{TV}}$.

\end{proof}

\begin{theorem}
\label{res:3.2}

If a strongly continuous linear symplectic group $T_t$ is implemented in the fixed representation, the free dynamics $\alpha_t^0$ preserves $\mathcal{M}$, and $S_h(A)=\int h(t)\alpha_t^0(A)dt$ preserves $\mathcal{M}$ for $h\in L^1$.

\end{theorem}

\begin{proof}

The free dynamics is given by pushforward of measures. Setting $\Theta(t,f)=T_tf$, we obtain a finite measure $\mu_h=\Theta_*(h(t)dt\otimes\mu)$, and Fubini's theorem gives
\[
S_h(B_\mu)=B_{\mu_h}.
\]

By linearity, dilations commute with $T_t$, and
\[
\|(d_r)_*\mu_h-\mu_h\|_{\mathrm{TV}}\le\|h\|_1\|(d_r)_*\mu-\mu\|_{\mathrm{TV}}.
\]

Pushforward by each individual $T_t$ also preserves scaling continuity. The assertion follows from the preceding theorem and $\|S_h\|\le\|h\|_1$.

\end{proof}

\begin{remark}
We have not established point-norm continuity of the time evolution here. For the general theory of actions not assumed to be point-norm continuous, see \cite{ref:2,ref:20}.

\end{remark}

\begin{theorem}
\label{res:3.3}

Let $T_t=e^{tB}$ for a bounded generator $B$. The following are equivalent: for every finite-dimensional subspace $E$ there exists a finite-dimensional subspace $F$ such that $T_tE\subset F$ for all $t\in\mathbb R$ (equivalently, the cyclic space of every direction is finite-dimensional); and $S_h(\mathcal{R})\subset\mathcal{R}$ for all $h\in L^1$.

\end{theorem}

\begin{proof}

Under finite-dimensional cyclicity, expand a finite product of Schwartz functions of fields as a Weyl integral. Its measure is scaling continuous and concentrated on a finite-dimensional free-invariant cyclic space $E$. It retains these properties after time averaging. Since the radial smoothing of Theorem 3.1 preserves concentration on $E$, Lemma 2.3 gives $B_\mu\in\mathcal{R}_E$. General products are treated by norm approximation. Conversely, the orbit measure on a time interval of a direction $f$ with an infinite-dimensional cyclic space assigns zero mass to every finite-dimensional subspace (by analyticity: if $T_sf\in E$ on a set of times of positive measure, composition with any continuous linear functional vanishing on $E$ gives the identically zero function, so the entire orbit lies in $E$). The operator $S_{1_{[0,t]}}(e^{-\phi(f)^2})$ is a nonzero positive element of the diffuse ideal ($t>0$), and does not belong to $\mathcal{R}$.

\end{proof}

\begin{remark}
This result is a consequence of the discussion in our previous paper \cite{ref:23} of dynamics that fail to preserve the resolvent CCR algebra.

\end{remark}

\begin{theorem}
\label{res:3.4}

When the free dynamics is implemented by $H_0$, the dynamics of $H=H_0+V_{\mathrm{int}}$ preserves $\mathcal{M}$ for every $V_{\mathrm{int}}\in\mathcal{M}_{\rm sa}$.

\end{theorem}

\begin{proof}

Put $K(s)=\alpha_s^0(V_{\mathrm{int}})$. By Theorem 3.2 the strong integral over any interval belongs to $\mathcal{M}$. For a norm-continuous $D(s)\in\mathcal M$, $\int_a^b D(s)K(s)\,ds$ can be approximated in norm by partition sums. Take a partition $\Pi:a=s_0<\cdots<s_n=b$ of the interval $[a,b]$ and put $|\Pi|=\max_j(s_{j+1}-s_j)$ and $\omega_D(\delta)=\sup_{s,u\in[a,b],\,|s-u|\leq\delta}\|D(s)-D(u)\|$. Then
\[
\left\|\int_a^bD(s)K(s)ds-\sum_jD(s_j)\int_{s_j}^{s_{j+1}}K(s)ds\right\|\le(b-a)\|V_{\mathrm{int}}\|\omega_D(|\Pi|).
\]

Each interval integral belongs to $\mathcal M$, and by norm continuity of $D$ the error tends to zero. Consequently, the Dyson terms $D_0=I$ and $D_{n+1}(t)=i\int_0^tD_n(s)K(s)ds$ belong to $\mathcal{M}$, with $\|D_n(t)\|\le(|t|\|V_{\mathrm{int}}\|)^n/n!$. Integral estimates show that each $D_n$ is norm continuous on compact time intervals, completing the induction. The series converges absolutely in norm and satisfies the strong integral equation $\Gamma_t=I+i\int_0^t\Gamma_s K(s)ds$. The Duhamel formula for bounded perturbations on the representation Hilbert space (see \cite[Theorem 3.1.33]{ref:5} and \cite[Section 4.8]{ref:29}), together with uniqueness of the integral equation by iteration, identifies it with the relative unitary $e^{itH}e^{-itH_0}$. Oriented integrals are used for negative times. The conclusion follows by composing the free dynamics with an inner automorphism.

\end{proof}

\section{Infinite-volume dynamics}\label{sec:4}

In this section, we investigate which dynamics can be defined on the measure-averaged extension of the CCR algebra in infinite volume.

\subsection{Lifting the thermodynamic limit}\label{sec:4.1}

Let $X_1=\ell^1(\Gamma;\mathbb R^2)\subset X=\ell^2(\Gamma;\mathbb R^2)$, and let $\mathcal{M}_1$ be the algebra generated by measure averages concentrated on $X_1$ and by $\mathcal{R}_1=\mathcal R_{X_1}$. The set $X_1$ is $\{f:\sum_x |f_x|<\infty\}$, and is a Borel subset of $X$ by considering suprema of finite partial sums. By the Borel inverse of the continuous injection $X_1\hookrightarrow X$, finite Borel measures on $X_1$ can be identified with finite Borel measures on $X$ concentrated on $X_1$. We assume $T_tX_1=X_1$ below. Since radial approximation and time-averaging pushforwards preserve this concentration, the results of the preceding section also hold for $\mathcal{M}_1$.

\begin{theorem}
\label{res:4.1}

Use a fixed free Hamiltonian $H_0$ on a countable lattice, and let the finite-volume perturbations be $V_\Lambda\in(\mathcal{M}_1)_{\rm sa}$. If $\alpha_t^\Lambda(A)=\operatorname{Ad}e^{it(H_0+V_\Lambda)}(A)$ converges in norm at every $t\in\mathbb R$ for all $A\in\mathcal{R}_1$, then it converges for all $A\in\mathcal{M}_1$ and the limit defines a group of automorphisms. Uniform convergence on compact time sets in the assumption implies uniform convergence in the conclusion. In this case, each limiting orbit is strong* continuous.

\end{theorem}

\begin{proof}

The assumption only specifies that the limit for each $A\in\mathcal R_1$ and each time is an element of $B(\mathcal H)$. We do not assume norm convergence on all of $\mathcal M_1$. Since every finite-volume perturbed dynamics preserves $\mathcal{M}_1$, the limits for elements of $\mathcal{R}_1$ belong to $\mathcal{M}_1$. The difference for a measure-average generator is bounded by
\[
\int\|\alpha_t^\Lambda(V(\phi(f)))-\alpha_t^{\Lambda'}(V(\phi(f)))\|d|\nu|(f).
\]

Here $f\mapsto V(\phi(f))$ is strongly continuous, so in a separable representation the integrand is measurable, and $2\|V\|_\infty$ is a dominating function. For the uniform version, the supremum over time can be taken over a countable dense subset (by strong continuity and lower semicontinuity of the norm).
Denote the norm difference between the two finite-volume dynamics by $g(t,f)$, and take a countable dense subset $D_T\subset[-T,T]$. Then
\[
\sup_{|t|\le T}g(t,f)=\sup_{t\in D_T}g(t,f).
\]

Dominated convergence along a countable cofinal sequence and the selection of a counterexample sequence establish the Cauchy property of the net.

Indeed, if the Cauchy property fails for a cofinal sequence $\Lambda_n\uparrow\Gamma$, then there exist $\varepsilon>0$ and $L_n,L'_n\supseteq\Lambda_n$ such that
\[
\|\alpha_t^{L_n}(C_\nu(V))-\alpha_t^{L'_n}(C_\nu(V))\|\geq\varepsilon,
\]
but dominated convergence implies that the left-hand side tends to zero. The same argument applies to convergence uniform in time by taking the supremum over the time interval. Multiplication and norm approximation extend convergence to the entire algebra. Isometry gives $\alpha_t^\Lambda\alpha_s^\Lambda(A)\to\alpha_t\alpha_s(A)$, so the group law and surjectivity by the inverse time follow. When convergence is uniform, the locally uniform limit of the strong* continuous finite-volume orbits is strong* continuous.

\end{proof}

\begin{remark}[On-site dynamics]

Consider the on-site harmonic term $h_x$ and bounded local interactions $\Phi(Z)\in(\mathcal R_{X_Z})_{\rm sa}$. Since the cyclic space of each finitely supported direction is finite-dimensional, the time averaging and Dyson expansion arguments of the preceding section apply within the local resolvent algebra $\mathcal{R}_{\rm loc}$. Under the summability and decay hypotheses of existing quasi-local thermodynamic limit theorems \cite[Theorem 2.1]{ref:27} (see also \cite{ref:28}), the norm limit on the local algebra preserves $\mathcal{R}_{\rm loc}$. No separate Fourier moment condition is required for this application. However, one must not assume norm density of the local algebra in $\mathcal{R}_1$.

\end{remark}

\subsection{Harmonically coupled oscillator systems and multi-site interactions}\label{sec:4.2}

On a connected graph of bounded degree, let $K=aI+J\Delta$ and $a,m,J>0$ and fix the harmonic dynamics. Taking as input the norm convergence on $\mathcal{R}_1$ established in \cite{ref:23} for the on-site perturbation $V_\Lambda=g\sum_{x\in\Lambda}V(Q_x)$, with $V\in C_0$ real-valued and $\int(1+u^2)|\widehat V(u)|du<\infty$, the lifting theorem yields a group of automorphisms on $\mathcal{M}_1$.

For a positive nonincreasing function $G$ on a countable metric space $(\Gamma,d)$, assume
\[
\sup_x\sum_yG(d(x,y))<\infty,\qquad
\sum_zG(d(x,z))G(d(z,y))\leq C_GG(d(x,y))
\]
and put $G_a(r)=e^{-ar}G(r)$. The free symplectic group preserving $X_1$ is implemented in a strongly continuous Weyl representation by a self-adjoint $H_0$. In what follows, the restriction of this representation to the Weyl CCR algebra of $X_1$ is assumed to be the GNS representation of a free-invariant regular state. Thus the free dynamics on $\mathcal N=\{W(f):f\in X_1\}''$ is weakly continuous. For the free dynamics, assume an estimate corresponding to \cite[Eq. (4.4)]{ref:27}:
\begin{equation}
|1-e^{i\sigma(T_tf,g)}|
\leq c_a e^{v_a|t|}\sum_{x,y}|f_x||g_y|G_a(d(x,y)).
\tag{4.1}
\label{eq:4.1}
\end{equation}

For each finite set $Z\subset\Gamma$, let $X_Z$ denote the space of directions supported on $Z$, and take a finite real signed even measure $\mu_Z\in\mathfrak S(X_Z)$. Put
\[
\Phi(Z)=B_{\mu_Z},\qquad V_\Lambda=\sum_{Z\subseteq\Lambda}\Phi(Z).
\]

\begin{theorem}[Multi-site interactions of Fourier-measure type]
\label{res:4.2}
In the above setting, suppose that the interaction satisfies
\begin{equation}
\sum_{Z\ni x,y}\int |f_x||f_y|\,d|\mu_Z|(f)
\leq\kappa_a G_a(d(x,y)),
\tag{4.2}
\label{eq:4.2}
\end{equation}
\begin{equation}
M:=\sup_y\sum_{Z\ni y}\int|f_y|\,d|\mu_Z|(f)<\infty.
\tag{4.3}
\label{eq:4.3}
\end{equation}

Here (4.1) and (4.2) are assumed to hold with the same $0<a\leq a_*$ (see \cite[Section 4]{ref:27}). Then $\alpha_t^\Lambda=\operatorname{Ad}(e^{it(H_0+V_\Lambda)})$ converges in point norm on $\mathcal M_1$ uniformly on compact time intervals, and the limit is a group of automorphisms of $\mathcal M_1$.

\end{theorem}

\begin{remark}
The assumption of real even measures ensures self-adjointness, and the above setting is chosen to match the cited Lieb--Robinson estimate \cite{ref:27}.

\end{remark}

\begin{proof}

Since the involution of a real even measure is given by reflection, self-adjointness follows. We use total variation in the integral estimates. The positive and negative parts in the Jordan decomposition of a real even measure are also even, so we can estimate each integral while retaining the sign of the perturbation. The assumptions on the GNS representation and the free dynamics permit direct application of \cite[Theorem 4.3]{ref:27}. The finite-volume perturbations belong to $\mathcal N$ as bounded strong integrals. Uniqueness of the integral equation for the relative unitaries identifies our perturbed dynamics with the bounded-perturbation dynamics of \cite[Proposition 4.1]{ref:27}. We make no claim that the cited theorem applies without the GNS assumption.
Put $m_y(Z)=\int |g_y|d|\mu_Z|(g)$. Integrating the uniform Weyl LR estimate of that theorem against the measure gives
\[
\|[\alpha_t^\Lambda(W(f)),\Phi(Z)]\|\le C_T\sum_{x\in\Gamma,y\in Z}|f_x|G_a(d(x,y))m_y(Z),\quad |t|\le T.
\]

To include multi-site terms crossing the boundary, for $\Lambda_m\subseteq\Lambda_n$ put $b_m(y)=\sum_{Z\ni y,\,Z\not\subseteq\Lambda_m}m_y(Z)$. For every $y$, $b_m(y)\to0$ and $0\le b_m(y)\le M$. By the Duhamel formula,
\[
\sup_{|t|\le T}\|\alpha_t^{\Lambda_n}(W(f))-\alpha_t^{\Lambda_m}(W(f))\|
\le TC_T\sum_{x,y}|f_x|G_a(d(x,y))b_m(y).
\]

By dominated convergence, using the bound $M\|f\|_1\sup_x\sum_yG_a(d(x,y))$, the right-hand side tends to zero. This supplements the boundary-term estimate in \cite[Theorem 5.1, Eq. (5.4)]{ref:27}. The same conclusion holds for the general finite-volume net by using a cofinal sequence and a counterexample sequence.
For $\lambda>0$, $R(\lambda,f)=-i\int_0^\infty e^{-\lambda s}W(-sf)ds$, and negative $\lambda$ are treated by taking adjoints. Dominated convergence gives uniform norm convergence for all resolvent generators. Each $\Phi(Z)$ belongs to $\mathcal M_{X_Z}$ by the characterization in terms of scaling-continuous measures. Note that $\mathcal M_{X_Z}=\mathcal R_{X_Z}$ by finite-dimensionality. The conclusion follows from finite-volume invariance by Theorem 3.4 and from Theorem 4.1.

\end{proof}

\par\medskip\noindent\textbf{Scope of applicability.}\par\smallskip

In the preceding theorem we restrict to real even measures in accordance with the even-measure condition in the cited work. For complex Hermitian measures, the lifting and boundary estimates apply without change if a corresponding LR estimate is obtained separately. Scaling continuity does not hold automatically for general finite measures. For example, a Dirac measure in a nonzero direction fails this condition, so we do not claim that the theorem covers arbitrary cosine-type interactions.

\begin{corollary}[Massive periodic lattices]
\label{res:4.3}

Let $\Gamma=\mathbb Z^d$, $K=k_0I+J\Delta$, and $k_0,m,J>0$. Put $G(r)=(1+r)^{-p}$ with $p>d$, and take interactions satisfying (4.2) and (4.3). Then the conclusion of Theorem 4.2 holds.

\end{corollary}

\begin{proof}

The triangle inequality for the lattice distance gives the two alternatives $d(x,z)\ge d(x,y)/2$ or $d(z,y)\ge d(x,y)/2$. Summability by $G(r/2)\le 2^pG(r)$ and $p>d$ implies the convolution condition. The generator on the field coefficients $(q,p)$ is
\[
B=\begin{pmatrix}0&-K\\ m^{-1}I&0\end{pmatrix}.
\]
$B$ is bounded on both $\ell^1$ and $\ell^2$. For any $\rho>0$, use the weighted row-sum norm $\|A\|_\rho=\sup_x\sum_y e^{\rho d(x,y)}\|A_{xy}\|$ of block matrices. This norm is submultiplicative, and since $B$ has finite propagation, $\|B\|_\rho<\infty$. Consequently, $\|(e^{tB})_{xy}\|\le e^{|t|\|B\|_\rho}e^{-\rho d(x,y)}$. Choosing $\rho>a$ gives $e^{-\rho r}\le C G_a(r)$, and $|1-e^{iu}|\le|u|$ together with the symplectic form yields the free LR estimate.
For the implementation, let $\Omega=(K/m)^{1/2}$ and put $j(q,p)=(m\Omega)^{-1/2}q+i(m\Omega)^{1/2}p$. The map $j$ is a symplectic isomorphism and defines a one-particle norm equivalent to the original Hilbert topology. Since $jB=i\Omega j$, we have $jT_t=e^{it\Omega}j$. By second quantization \cite[Section 5.2.1]{ref:6}, the free dynamics is implemented by $H_0=d\Gamma(\Omega)$ in the Fock representation of this one-particle space, and the vacuum state is invariant under the free dynamics. The space $jX_1$ is dense in the one-particle space, and the coherent vectors in these directions are total by continuity and totality of all coherent vectors. Thus the vacuum is cyclic for the Weyl algebra of $X_1$, and this representation is the GNS representation of the vacuum state. Since the vacuum state is regular, it satisfies the representation condition of Theorem 4.2.

\end{proof}

\par\medskip\noindent\textbf{Examples.}\par\smallskip

For an even real-valued Schwartz function $V$, the interactions $V(Q_x)$, $V(Q_x-Q_y)$, and $V(P_x-P_y)$ have real even scaling-continuous measures obtained by pushing their Fourier densities forward to the corresponding one-dimensional directions. If the interaction has finite range and its coefficients and Fourier moments are uniformly bounded, the preceding conditions are satisfied. Similarly, multivariable even real-valued Schwartz functions $U(Q_{x_1},\dots,Q_{x_k})$ can be treated using multivariable Fourier densities. For long-range interactions, conditions (4.2) and (4.3) must be verified directly for the interaction coefficients.

\section{Dynamics on the quotient algebra}\label{sec:5}

Invertible continuous linear maps preserve concentration on finite-dimensional subspaces and diffuseness, so $P_{\mathrm{fin}}$ commutes with the free dynamics. Intersecting the subspaces supporting the finite-dimensional concentration component of a measure concentrated on $X_1$ with $X_1$ also yields $P_{\mathrm{fin}}(\mathcal{M}_1)=\mathcal{R}_1$. Write the restriction to the zero subspace as $P_{\{0\}}(A)=\chi(A)I$, defining a character $\chi$. Below we establish a theorem on quotient dynamics that is not limited to sums of single-field potentials.

\begin{theorem}[Free quotient dynamics]
\label{res:5.1}

Suppose that the free dynamics is implemented in the fixed representation and that the generator $B$ of $T_t=e^{tB}$ is bounded. Assume that the cyclic space $\operatorname{span}\{T_tf:t\in\mathbb R\}$ of every nonzero $f\in X$ is infinite-dimensional. For every $A\in\mathcal{M}$ and $h\in L^1(\mathbb R)$,
\begin{equation}
P_{\mathrm{fin}}(S_h(A))=\chi(A)\left(\int_{\mathbb R}h(s)ds\right)I
\tag{5.1}
\label{eq:5.1}
\end{equation}
holds. For every bounded self-adjoint element $V_{\mathrm{int}}\in\mathcal{M}$, the relative unitary $\Gamma_t=e^{it(H_0+V_{\mathrm{int}})}e^{-itH_0}$ satisfies $P_{\mathrm{fin}}(\Gamma_t)=e^{it\chi(V_{\mathrm{int}})}I$. Consequently,
\begin{equation}
P_{\mathrm{fin}}\alpha_t^{H_0+V_{\mathrm{int}}}=\alpha_t^0P_{\mathrm{fin}},\qquad
\alpha_t^{H_0+V_{\mathrm{int}}}(A)-\alpha_t^0(A)\in\mathcal{J}_d.
\tag{5.2}
\label{eq:5.2}
\end{equation}

In particular, $\mathcal{J}_d$ is invariant. If $T_tX_1=X_1$, the same results hold for $\mathcal{M}_1$, $\mathcal{J}_d\cap\mathcal{M}_1$, and the quotient $\mathcal{R}_1$. The same quotient dynamics is obtained for norm thermodynamic limits of bounded perturbations satisfying the assumptions of the lifting theorem.

\end{theorem}

\begin{proof}

First, for $\mu\in\mathfrak S$ and a closed linear subspace $E$, restriction commutes with dilation, so $\mu|_E\in\mathfrak S$. Combining the total variation approximation by radial smoothing with the restriction formula for measure-average generators gives $P_E(B_\mu)=B_{\mu|_E}$. In particular, $\chi(B_\mu)=\mu(\{0\})$.

Fix a finite-dimensional subspace $E$. The orbit of a nonzero $f$ is not contained in $E$, so there exists $s_0$ such that $T_{s_0}f\notin E$. By the Hahn--Banach theorem, we can choose a continuous real linear functional vanishing on $E$ but not on $T_{s_0}f$. Its composition with the orbit is a nontrivial analytic function. Hence the set of times for which $T_sf\in E$ is Lebesgue null. Put $\Theta(s,f)=T_sf$ and take the time-averaged measure $\mu_h=\Theta_*(h(s)ds\otimes\mu)$. Fubini's theorem gives
\[
\mu_h|_E=\mu(\{0\})\left(\int h(s)ds\right)\delta_0.
\]

This is an equality of complex measures: estimation with respect to $|h(s)|ds\otimes|\mu|$ shows that the contributions from nonzero directions vanish. Therefore $P_E(S_h(B_\mu))$ is the same scalar for every finite-dimensional $E$. Passing to the limit $P_{\mathrm{fin}}$, using norm density and $\|S_h\|\le\|h\|_1$, yields (5.1).

Put $K(s)=\alpha_s^0(V_{\mathrm{int}})$. The image of an arbitrary interval integral under $P_{\mathrm{fin}}$ is $(b-a)\chi(V_{\mathrm{int}})I$. Applying $P_{\mathrm{fin}}$ to the norm-convergent partition sums in the proof of the Dyson expansion gives
\[
P_{\mathrm{fin}}(D_{n+1}(t))=i\chi(V_{\mathrm{int}})\int_0^t P_{\mathrm{fin}}(D_n(s))ds.
\]

The right-hand side is a norm integral. Starting with $D_0=I$ gives $P_{\mathrm{fin}}(D_n(t))=(it\chi(V_{\mathrm{int}}))^nI/n!$ for both positive and negative times. Summing the series yields $P_{\mathrm{fin}}(\Gamma_t)=e^{it\chi(V_{\mathrm{int}})}I$. By self-adjointness, $\chi(V_{\mathrm{int}})$ is real, and the phase cancels in conjugation.

Indeed, by the homomorphism property,
\[
\begin{aligned}
P_{\mathrm{fin}}(\alpha_t^{H_0+V_{\mathrm{int}}}(A))
&=P_{\mathrm{fin}}(\Gamma_t)P_{\mathrm{fin}}(\alpha_t^0(A))P_{\mathrm{fin}}(\Gamma_t)^*\\
&=e^{it\chi(V_{\mathrm{int}})}\alpha_t^0(P_{\mathrm{fin}}(A))e^{-it\chi(V_{\mathrm{int}})}\\
&=\alpha_t^0(P_{\mathrm{fin}}(A)).
\end{aligned}.
\]

Using commutation with the free dynamics yields (5.2). Considering the inverse time gives invariance of the kernel. Restriction to $\mathcal{M}_1$ follows from the invariance established above. For the thermodynamic limit, contractivity of $P_{\mathrm{fin}}$ permits the commutation relation to be passed to the limit at each time. Convergence of the relative unitaries themselves or of the scalar phases need not be assumed.

\end{proof}

\begin{corollary}[Quotient dynamics of massive periodic crystals]
\label{res:5.2}

For the massive periodic lattice $\Gamma=\mathbb Z^d$ considered above ($d\ge1$, $k_0,m,J>0$), the limiting dynamics of all interactions in Corollary 4.3 satisfies $P_{\mathrm{fin}}\alpha_t=\alpha_t^0P_{\mathrm{fin}}$ on $\mathcal{M}_1$. The same conclusion holds for arbitrary bounded self-adjoint perturbations in the algebra and for their norm thermodynamic limits satisfying the assumptions of the lifting theorem.

\end{corollary}

\begin{proof}

On the one-particle space, $jT_t=e^{it\Omega}j$, and under the Fourier transform $\Omega$ becomes multiplication by
\[
\omega(k)=\left(\frac{k_0+2J\sum_{r=1}^d(1-\cos k_r)}{m}\right)^{1/2},\quad k\in\mathbb T^d.
\]

Fixing $k_2,\ldots,k_d$, the assumption $J>0$ implies that each level set contains at most finitely many possible values of $k_1$ modulo $2\pi$. By Fubini's theorem, every level set has Haar measure zero, so $\Omega$ has no eigenvalues. If a nonzero real cyclic space were finite-dimensional, the complex linear span of its image under $j$ would be nonzero, finite-dimensional, and invariant under $e^{it\Omega}$; boundedness and differentiation would then imply invariance under $\Omega$. The restriction would have an eigenvector, a contradiction. Theorem 5.1 therefore applies. The finite-volume perturbations belong to $\mathcal{R}_1$, and the conclusion passes to their norm limit dynamics.

\end{proof}

\par\medskip\noindent\textbf{Scope and interpretation.}\par\smallskip

Infinite-dimensional cyclicity of all nonzero directions does not follow automatically for general connected graphs. However, on a connected infinite graph of bounded degree with $J>0$, the site position directions have infinite-dimensional cyclic spaces: $K^r\delta_x$ is nonzero at vertices at distance $r$ and vanishes there for lower powers (contributions from shortest paths have the same sign, so there is no cancellation). For finite sums of single-field potentials in these directions, interval integrals are diffuse apart from the constant term, and the same Dyson argument gives free quotient dynamics. On periodic lattices the conclusion applies more generally to all the multi-site interactions under consideration. This does not assert that the physical effects of the interaction vanish in arbitrary states; it asserts that the difference between the interacting and free evolutions of each observable belongs to the diffuse ideal. Nor does it imply that the original resolvent algebra itself is invariant under the interacting dynamics.

\begin{corollary}[Outerness of the dynamics]
\label{res:5.3}

For the free dynamics, if $T_t\neq I$, then $\alpha_t^0$ is an outer automorphism of $\mathcal R$. Under the assumptions of Theorem 5.1, the interacting dynamics on $\mathcal M$ satisfying (5.2) is also outer when $T_t\neq I$. If $T_tX_1=X_1$, the same conclusions hold for $\mathcal R_1$ and $\mathcal M_1$, respectively. In particular, the result applies to norm thermodynamic limits on $\mathcal M_1$ satisfying the assumptions of Theorem 5.1. For the massive periodic lattice of Corollary 5.2, outerness holds at every nonzero time.

\end{corollary}

\begin{proof}

Suppose there exists a unitary $U\in\mathcal R$ such that $\alpha_t^0=\operatorname{Ad}(U)$. For a nonzero $f\in X$, put $E=\operatorname{span}_{\mathbb R}\{f\}$. Since $\mathcal R_E$ is commutative, in the image of the restriction homomorphism $P_E$,
\[
P_E(\alpha_t^0(A))=P_E(U)P_E(A)P_E(U)^*=P_E(A)
\]
holds. Consequently, for $\lambda\neq0$,
\[
P_E(R(\lambda,T_tf))=R(\lambda,f).
\]

By the restriction formula of Theorem 2.7, the left-hand side vanishes unless $T_tf\in E$, so there exists a real number $c$ such that $T_tf=cf$. Furthermore, $R(\lambda,cf)=R(\lambda,f)$ implies $\phi(cf)=\phi(f)$. By nondegeneracy of the symplectic form and the Weyl conjugation formula, $f\neq0$ implies $\phi(f)\neq0$, and thus $c=1$. Since this argument holds for every direction, $T_t=I$, contradicting the assumption.

Next, suppose there exists a unitary $U\in\mathcal M$ such that $\alpha_t=\operatorname{Ad}(U)$. Since $P_{\mathrm{fin}}$ is a surjective unital $*$-homomorphism, (5.2) gives, for every $A\in\mathcal R$,
\[
\begin{aligned}
\alpha_t^0(A)
&=P_{\mathrm{fin}}(\alpha_t(A))\\
&=P_{\mathrm{fin}}(U)AP_{\mathrm{fin}}(U)^*
\end{aligned}.
\]

Since $P_{\mathrm{fin}}(U)$ is a unitary in $\mathcal R$, this contradicts the outerness of $\alpha_t^0$.

For $\mathcal R_1$ and $\mathcal M_1$, the same argument applies with $f\in X_1$. Since $X_1$ is dense in $X$ and $T_t$ is continuous, if $T_t$ is the identity on $X_1$, it is also the identity on $X$. In particular, for the massive periodic lattice, the continuous dispersion relation $\omega(k)$ is nonconstant because $J>0$. For $t\neq0$, if $T_t=I$, then $e^{it\omega(k)}=1$ almost everywhere and hence, by continuity, for every $k$. But on the connected torus this would imply that $\omega$ is constant, a contradiction.

\end{proof}

\begin{remark} Being an inner automorphism of an algebra is distinct from being implemented by a unitary in a fixed representation. Indeed, the free dynamics is implemented in the fixed representation by $e^{itH_0}$, but is an outer automorphism of the resolvent algebra if $T_t\neq I$. For the ideal structure of the ordinary resolvent algebra, see \cite{ref:7}. This corollary uses free quotient dynamics to obtain outerness of the interacting dynamics on the extended algebra as well; it makes no assertion about unitary implementability of the thermodynamic limit in the fixed Fock representation.

\end{remark}

\section{The minimal algebra closed under time averaging and dynamical consequences}\label{sec:6}

\subsection{The minimal algebra closed under time averaging}\label{sec:6.1}

Put $\mathcal A^{(0)}=\mathcal{R}_1$ and $\mathcal A^{(n+1)}=C^*(\mathcal A^{(n)},\{S_h(A):A\in\mathcal A^{(n)},h\in L^1\})$, and let $\mathcal A_\infty=\overline{\bigcup_n\mathcal A^{(n)}}$. This is the smallest unital $C^*$-subalgebra containing $\mathcal R_1$ and closed under every $S_h$, and is contained in $\mathcal{M}_1$. We do not assert that it coincides with the smallest dynamically invariant algebra.

\begin{proposition}[Dynamics on the smaller extended algebra]
\label{res:6.1}

Suppose that the free dynamics preserves $X_1$ and is unitarily implemented in the fixed representation. Then $\mathcal A_\infty$ is invariant under the free dynamics and under the dynamics of $H_0+V_{\mathrm{int}}$ for every bounded self-adjoint element $V_{\mathrm{int}}\in\mathcal A_\infty$. Moreover, if all finite-volume perturbations $V_\Lambda$ belong to $\mathcal A_\infty$ and a norm thermodynamic limit exists on $\mathcal{R}_1$, the limit from the lifting theorem restricts to a group of automorphisms of $\mathcal A_\infty$.

\end{proposition}

\begin{proof}

From $T_tX_1=X_1$ it follows that $\mathcal{R}_1$ is invariant under the free dynamics. Putting $h_u(s)=h(s-u)$ gives $\alpha_u^0S_h(A)=S_{h_u}(A)$, so by induction each $\mathcal A^{(n)}$ is free-invariant, as is its norm closure. By $\|S_h\|\leq\|h\|_1$, norm approximation from the union gives $S_h(\mathcal A_\infty)\subseteq\mathcal A_\infty$. Thus the preceding Dyson partition-sum argument applies to this unital subalgebra and yields invariance under bounded perturbations. By the lifting theorem, norm convergence holds on $\mathcal{M}_1$, and the finite-volume dynamics preserves $\mathcal A_\infty$ for positive as well as negative times. By norm closedness and the inverse-time relation, the limiting dynamics is also a group of automorphisms on $\mathcal A_\infty$.

\end{proof}

\begin{remark}
In Theorem 4.2, $V_\Lambda\in\mathcal{R}_1$, so the same limiting dynamics acts on both extended algebras. The algebra $\mathcal{M}_1$ is constructed using the space of field directions and summability, and is useful in that it has explicit measure generators and a split surjection independent of the free dynamics. In contrast, $\mathcal A_\infty$ depends on the chosen free dynamics and is minimal only with respect to closure under time averaging.

\end{remark}

\begin{proposition}
\label{res:6.2}

For a bounded harmonic generator on an infinite lattice, if no nonzero orbit remains entirely in the position-direction subspace $Y=\{(q,0):q\in\ell^2(\Gamma;\mathbb R)\}\subset X=\ell^2(\Gamma;\mathbb R)\oplus\ell^2(\Gamma;\mathbb R)$, then $\mathcal A_\infty\subsetneq\mathcal{M}_1$.

\end{proposition}

\begin{proof}

The space $Y$ is closed in $\ell^2$. By analyticity, the times when a nonzero orbit enters $Y$ form a null set. The restriction formula for scaling-continuous measures is $P_Y(B_\mu)=B_{\mu|Y}$; this follows from the total variation approximation by radial smoothing and the restriction formula on the generators. Fubini's theorem gives $P_YS_h(B_\mu)=\mu(\{0\})\left(\int_\mathbb R h(s)\,ds\right)I$. Hence, using $P_Y(\mathcal R_1)=\mathcal R_{Y\cap X_1}$ and the definition of the generating sequence, induction yields
\[
P_Y(\mathcal A_\infty)=\mathcal R_{Y\cap X_1}.
\]

For independent standard normal random variables $\xi_n$ and the site position basis $e_n$, consider the distribution $\nu$ of $\sum 2^{-n}\xi_ne_n$. Since
\[
\mathbb E\sum_{n\geq1}2^{-n}|\xi_n|=\mathbb E|\xi_1|<\infty,
\]
$\nu$ is concentrated on $X_1\cap Y$. For any finite-dimensional subspace $E$, choose a nonzero continuous linear functional $\ell$ on $Y$ vanishing on $E\cap Y$. Its image has a normal distribution with variance $\sum_{n\geq1}4^{-n}|\ell(e_n)|^2>0$, so that subspace has measure zero. Note that we do not require radial scaling continuity of the measure $\nu$ itself in the measure-average generator. The operator $D=C_\nu(e^{-x^2})$ is nonzero and positive, with $P_YD=D$ and $P_{\mathrm{fin}}D=0$. If $D\in\mathcal A_\infty$, then
\[
D=P_YD\in\mathcal R_{Y\cap X_1},\qquad D=P_{\mathrm{fin}}D=0,
\]
a contradiction. Thus $D\notin\mathcal A_\infty$.

\end{proof}

\begin{remark}
For coupled massive periodic lattices, the momentum component of the time derivative of a position direction $(q,0)$ is $m^{-1}q$, so the assumptions of Proposition 6.2 hold. Furthermore, by infinite-dimensional cyclicity of site directions, taking the nonzero positive time average used in the proof of Theorem 3.3 for a site direction yields an element of $\mathcal A_\infty\setminus\mathcal R$, and we obtain $\mathcal{R}_1\subsetneq\mathcal A_\infty\subsetneq\mathcal{M}_1$. Time averaging is the averaging of observables along free orbits, whereas general measure averaging allows averaging over distributions of field directions. The latter need not be generated by the former alone. The point-norm continuous elements form an invariant C*-subalgebra, but its detailed structure is beyond the scope of this paper.

\end{remark}

\subsection{The diffuse ideal and dynamical consequences}\label{sec:6.2}

The split surjection gives not only the quotient dynamics but also identifies the mechanism by which invariance of the original resolvent algebra fails. In the following, $\alpha$ denotes bounded-perturbation dynamics satisfying the hypotheses of Theorem 5.1 or its norm thermodynamic limit.

\begin{corollary}[Characterization of non-membership by the diffuse ideal]
\label{res:6.3}

For $A\in\mathcal{R}_1$ and $t\in\mathbb R$, put $D_t(A)=\alpha_t(A)-\alpha_t^0(A)$. Then $D_t(A)\in\mathcal{J}_d\cap\mathcal{M}_1$, and
\begin{equation}
\alpha_t(A)\in\mathcal{R}_1\quad\Longleftrightarrow\quad D_t(A)=0.
\tag{6.1}
\label{eq:6.1}
\end{equation}

Furthermore, writing $\mathcal R_2=\mathcal{R}_X=\mathcal{R}$,
\begin{equation}
\tfrac12\|D_t(A)\|\leq\operatorname{dist}(\alpha_t(A),\mathcal R_2)
\leq\operatorname{dist}(\alpha_t(A),\mathcal{R}_1)\leq\|D_t(A)\|.
\tag{6.2}
\label{eq:6.2}
\end{equation}

Thus, for these inputs, membership in $\mathcal R_2$ is also equivalent to $D_t(A)=0$.

\end{corollary}

\begin{proof}

The quotient dynamics identity and $P_{\mathrm{fin}}(A)=A$ give
\[
P_{\mathrm{fin}}(D_t(A))=\alpha_t^0(P_{\mathrm{fin}}(A))-\alpha_t^0(A)=0.
\]

The free dynamics preserves $\mathcal{R}_1$. If $\alpha_t(A)\in\mathcal R_2$, then $D_t(A)\in\mathcal R_2\cap\ker P_{\mathrm{fin}}=\{0\}$. Conversely, if the interacting and free evolutions agree, the evolved observable belongs to $\mathcal{R}_1$. Translation by $\alpha_t^0(A)\in\mathcal{R}_1$ leaves the distances to both algebras unchanged. The first inequality follows from the distance estimate of Section 2.2, the second from the inclusion of the algebras, and the last from using the free evolution as the approximating element.

\end{proof}

\begin{remark}
The distance estimate in the common local model was already obtained in our previous paper and is not claimed as an independent novelty here. The advance provided by the split extension is that, under the hypotheses of free quotient dynamics, the difference between the two evolutions of a general original observable belongs to the diffuse ideal, and its nonvanishing is equivalent to non-membership. This distinguishes the algebraic mechanism of non-membership from the proof that a particular interaction changes a particular observable. In the common setting of massive nearest-neighbor lattices, Main Theorem IV of \cite{ref:23} establishes the latter for nonzero on-site perturbations satisfying the Fourier moment conditions of that paper, for a fixed local momentum resolvent $A=R(\lambda,(0,\delta_o))$ at every sufficiently small nonzero time. Its norm limit uses the same fixed free dynamics as in the present paper. Hence the non-membership estimate of the previous paper is consistent with (6.2). Our algebraic argument does not replace the proof of nonvanishing, nor do we claim a generalization of nonvanishing to arbitrary multi-site perturbations or all nonzero times. We also do not assert norm convergence of free-boundary approximations.

\end{remark}

\begin{proposition}[States factoring through the free quotient dynamics]
\label{res:6.4}

Let $I_1=\mathcal{J}_d\cap\mathcal{M}_1$. Under the hypotheses for the quotient dynamics, the states on $\mathcal{M}_1$ annihilating $I_1$ are precisely those of the form $\widetilde\omega=\omega\circ P_{\mathrm{fin}}$ for a state $\omega$ on $\mathcal{R}_1$. For every $A\in\mathcal{M}_1$,
\[
\widetilde\omega(\alpha_t(A))=\omega(\alpha_t^0(P_{\mathrm{fin}}(A)))
=\widetilde\omega(\alpha_t^0(A)).
\]

On an infinite lattice, these states cannot extend to normal states on $B(\mathcal H)$ in the fixed Fock representation.

\end{proposition}

\begin{proof}

The first assertion follows from the correspondence between states on a quotient by a closed ideal and states annihilating that ideal, and the displayed identity follows from the quotient dynamics relation. For the last assertion, take the diffuse Gaussian measure $\nu$ concentrated on the position directions of $X_1$ used in the preceding proof of strict inclusion. Its average $D=C_\nu(e^{-x^2})$ belongs to $I_1$. By spectral calculus, each $e^{-\phi(f)^2}$ has trivial kernel and strictly positive expectation in every nonzero vector. This property is preserved by integration, so the positive operator $D\geq0$ has trivial kernel. A normal state on $B(\mathcal H)$ is represented by a positive trace-class operator of trace one \cite[Theorem III.2.1.4]{ref:4}, and hence its expectation on $D$ is strictly positive.

Writing the density operator as $\rho=\sum_j p_j|\psi_j\rangle\langle\psi_j|$ (with $p_j\geq0$ and $\sum_jp_j=1$), we have
\[
\operatorname{Tr}(\rho D)=\sum_jp_j\langle\psi_j,D\psi_j\rangle>0.
\]

On the other hand, for a state factoring through the quotient,
\[
\widetilde\omega(D)=\omega(P_{\mathrm{fin}}D)=0,
\]
a contradiction.

\end{proof}

\begin{remark}
Thus free quotient dynamics does not imply that the physical effects of interactions disappear in the fixed representation. Rather, it describes a class of states insensitive to the diffuse ideal. States that do not annihilate the ideal may detect the effects of interactions, but need not do so for every observable or time. For instance, if $D_t(A)\ne0$, there is a vector state in a faithful representation whose expectation on this difference is nonzero. We do not identify the quotient with spatial coarse-graining or thermodynamic phases.

\end{remark}

\begin{notice}[Strong closure of the diffuse ideal and non-normality of the quotient]

In infinite dimensions, as in the proof of Proposition 6.4, choose an infinite-rank Gaussian probability measure $\nu$ assigning zero mass to finite-dimensional subspaces, and let $D=C_\nu(e^{-x^2})\in\mathcal{J}_d$. In every nonzero integrated representation $\pi$ naturally constructed from a jointly strongly continuous Weyl representation, $\pi(D)$ is positive and injective. Continuous functional calculus gives
\[
d_n=D(D+n^{-1}I)^{-1}\in\mathcal{J}_d,\qquad
0\leq d_n\leq I,\qquad \pi(d_n)\xrightarrow{\mathrm{s}}I.
\]

For every $A\in\mathcal{M}$, $d_n A\in\mathcal{J}_d$ and $\pi(d_n A)\to\pi(A)$ strongly. Consequently,
\[
\overline{\pi(\mathcal{J}_d)}^{\mathrm{s}}
=\pi(\mathcal{M})''=\pi(\mathcal{R})''.
\]

The same argument applies to $\mathcal{M}_1,\mathcal{R}_1,I_1$ on infinite lattices, using the diffuse Gaussian measure on $X_1$ in the proof of the preceding proposition.

In particular, $P_{\mathrm{fin}}$ cannot be extended to a normal map on the von Neumann closure in any of these natural integrated representations. If such an extension existed, since it is the identity on $\pi(\mathcal{R})$, ultraweak density would imply that it is the identity on the closure, contradicting the fact that it annihilates $D$. Moreover, since $\pi(d_n)$ converges monotonically and strongly to $I$, states factoring through the quotient cannot extend to normal states on the von Neumann closure of this integrated representation. Strong-operator density of the ideal does not contradict its being a proper norm-closed ideal of the $C^*$-algebra.

\end{notice}

\section{Conclusion}\label{sec:7}

The measure-averaged algebra is an explicit observable algebra accommodating linear free dynamics and bounded perturbations within the algebra, and lifting existing thermodynamic limits. For massive periodic lattices, the quotient dynamics of general bounded perturbations within the algebra and of the thermodynamic limits of the multi-site interactions considered above is free. The difference between the interacting and free dynamics belongs to the diffuse ideal but does not vanish on the entire observable algebra. For original observables, non-membership is equivalent to nonvanishing of the difference between their evolutions. States factoring through the free quotient dynamics are distinguished from normal states in the fixed Fock representation. When the finite-volume perturbations belong to the minimal algebra closed under time averaging, the limiting dynamics also restricts to that algebra. The main results hold within the scope of strongly continuous Weyl representations, a fixed free dynamics, and the specified moment conditions.

\section*{Declaration of Generative AI Use}

The author used ChatGPT (OpenAI) to assist with manuscript preparation, translation, organization and editing, mathematical discussions, and the exploration of proof strategies. The author assumes responsibility for the final mathematical verification and the accuracy of the citations.

\section*{Funding}

This research received no external funding.

\section*{Conflict of Interest}

The author has no conflicts of interest to disclose in relation to this paper.

\section*{Data Availability}

Data sharing is not applicable as no datasets were generated or analysed.

\end{document}